\documentclass[aps,prx,twocolumn,superscriptaddress,nofootinbib,nobalancelastpage,longbibliography]{revtex4-2}
\usepackage[T1]{fontenc}
\usepackage[utf8]{inputenc}
\usepackage{lmodern}
\usepackage{microtype}        
\usepackage{amsmath,amssymb,amsthm,mathtools}
\usepackage{bm,braket,physics}
\usepackage{graphicx}
\usepackage[caption=false]{subfig}
\usepackage{xcolor}
\newcommand{\supp}{\operatorname{supp}}
\usepackage{hyperref}
\usepackage{listings}
\usepackage{multirow}
\usepackage{tabularx}
\usepackage{longtable}
\usepackage{array,ltablex,booktabs}
\usepackage{algorithm}
\usepackage{algpseudocode}
\makeatletter
\AtBeginDocument{%
  \expandafter\edef\csname ftype@algorithm\endcsname{\the\c@float@type}%
}
\makeatother

\algrenewcommand\algorithmicrequire{\textbf{Input:}}
\algrenewcommand\algorithmicensure{\textbf{Output:}}

\newcommand{\wt}{\operatorname{wt}}

\hypersetup{colorlinks=true, citecolor=black, linkcolor=blue, urlcolor=blue}

\AtBeginDocument{%
  \setlength{\abovedisplayskip}{8pt}
  \setlength{\belowdisplayskip}{8pt}
}

\begin{document}

\title{Quantum LDPC Code Optimization Through Adversarial Games}

\author{Dayeon Yoo}
\thanks{udayeon@unm.edu}
\affiliation{Center for Quantum Information and Control, University of New Mexico, NM 87131, USA}
\affiliation{Department of Electrical and Computer Engineering, University of New Mexico, NM 87131, USA}

\author{Milad Marvian}
\thanks{mmarvian@unm.edu}
\affiliation{Center for Quantum Information and Control, University of New Mexico, NM 87131, USA}
\affiliation{Department of Electrical and Computer Engineering, University of New Mexico, NM 87131, USA}

\date{\today}

\begin{abstract}
Quantum low-density parity-check (qLDPC) codes offer favorable encoding-rate and distance trade-offs, motivating extensive research on new qLDPC code families. However, discovering promising qLDPC code families does not necessarily identify their best-performing instances, since different choices within the same family can yield substantially different performance. Optimizing codes within established families is therefore important, but can be challenging due to the potentially large search spaces and the high computational cost of evaluating candidate codes. To address this challenge, we introduce an adversarial game framework for heuristic code optimization, in which an adversarial environment iteratively identifies minimum-weight undetectable errors, while a code optimizer selects modifications to make as many of the identified errors detectable as possible. We evaluate candidate codes using a truncated weight enumerator cost function as a proxy for the more computationally expensive logical error rate. We apply this framework to optimize symmetric hypergraph product (HGP) codes and bivariate bicycle (BB) codes, using Tanner graph modifications for the former and polynomial modifications for the latter. For both code families, the search typically increases code distance and reduces logical error rates relative to the initial codes. For a representative HGP benchmark, the optimization runtime is several orders of magnitude shorter than those of previous random walk and simulated annealing searches that use the logical error rate as the cost function. We report an extensive collection of optimized codes with block lengths of up to $2500$ qubits for HGP codes and $800$ qubits for BB codes, which may be of interest for near-term implementations. These results demonstrate how information about low-weight undetectable errors enables efficient exploration and optimization of large qLDPC code design spaces.
\end{abstract}

\maketitle
\section{Introduction}
Quantum error correction is essential for scalable fault-tolerant quantum computing, protecting logical information against physical errors using quantum error-correcting codes. Quantum low-density parity-check (qLDPC) codes are particularly promising because they employ low-weight stabilizer checks, with each physical qubit participating in only a constant number of checks. Surface codes~\cite{PhysRevA.86.032324,KITAEV20032,Dennis_2002} are among the most widely studied qLDPC codes due to their geometrically local checks and compatibility with two-dimensional architectures. However, their physical-qubit overhead per encoded logical qubit grows quadratically with the code distance.

Relaxing strict two-dimensional locality allows qLDPC codes to achieve more favorable tradeoffs between encoding rate and code distance than surface codes~\cite{MacKay_2004,Breuckmann_2021,panteleev2022asymptoticallygoodquantumlocally}. Prominent examples include hypergraph product (HGP) codes~\cite{Tillich_2014} and bivariate bicycle (BB) codes~\cite{bbcode}. Recent studies have further developed these families through cyclic HGP codes~\cite{aydin2026cyclichypergraphproductcode}, coprime BB codes~\cite{Wang_2026}, and BB codes generated from graph coverings~\cite{symons2026sequencesbivariatebicyclecodes}. Related work has also investigated generalized toric codes on twisted tori~\cite{Liang_2025} and extensions of bicycle codes to multivariate polynomials~\cite{voss2025multivariatebicyclecodes} and more general group algebras~\cite{liu2026bivariatebicyclecodesgroup}. Other works have introduced more general qLDPC constructions, including lifted-product codes~\cite{Panteleev_2022}, radial codes~\cite{Scruby_2026}, non-Abelian codes~\cite{hong2026quantumldpccodesdesign,bhardwaj2026highrateqldpcprocessors} and coset-based codes~\cite{aydin2026breakingbicycleframecosetbased}.

However, discovering promising qLDPC code families does not automatically identify their best-performing instances. Different choices within the same family can have substantially different performance. Optimizing codes within established families is therefore important, but presents two main challenges. First, the search space grows rapidly with code size, making exhaustive exploration computationally impractical. Second, evaluating candidate performance can be computationally expensive, particularly when repeated decoding simulations are required. Efficient optimization therefore requires both identifying promising code modifications and evaluating the resulting candidates at a low computational cost.

To address the large search space, several computational approaches have been developed to optimize error-correcting codes. In classical LDPC code design, low-weight codewords and trapping sets have also been studied as structures associated with poor decoding performance~\cite{vasic2008eliminatingtrappingsetslowdensity,battaglioni2018connections}, including methods that modify Tanner graphs to eliminate harmful trapping sets~\cite{asvadi2010loweringerrorfloorldpc}. Reinforcement learning has been explored for adapting surface codes to different noise models~\cite{Nautrup_2019} and reducing the weights of stabilizer checks~\cite{he2025discoveringhighlyefficientlowweight}. For HGP codes, Freire \textit{et al.}~\cite{freire2025optimizinghypergraphproductcodes} explored local Tanner-graph modifications using random walks, simulated annealing, and reinforcement learning, with a cost function based on Monte Carlo estimates of the logical error rate under the quantum erasure channel. For BB codes, Chengyu \textit{et al.}~\cite{chengyu2026bayesianoptimizationquantumerrorcorrecting} employed Bayesian optimization with learned performance prediction. Evolutionary algorithms have also been employed for quantum code discovery~\cite{webster2024engineeringquantumerrorcorrection}, with recent studies incorporating LLM guidance to discover BB codes~\cite{cruzbenito2026evolutionarydiscoverybivariatebicycle,cruzbenito2026largelanguagemodelguideddiscovery} and to evolve qLDPC code construction programs~\cite{liu2026largelanguagemodeldiscoveryquantumldpc}. In addition, multi-agent frameworks have also been explored for automated qLDPC code discovery~\cite{qian2026multiagentdiscoverypracticalquantum}, and more relevant to our work, game-theoretic approaches have also been explored for quantum code discovery~\cite{guerrero2026gametheoreticdiscoveryquantumerrorcorrecting}. In this approach, code optimization is formulated as a game among players representing different code design objectives, such as distance, encoding rate, and hardware connectivity, and simulated annealing is used to search for approximate Nash equilibria.
 
\begin{figure*}[t]
    \centering
    \begin{minipage}[c]{0.30\linewidth}
        \vspace{0pt}
        \centering
        \subfloat[Adversarial game\label{fig:game_cartoon}]{%
            \includegraphics[width=\linewidth]{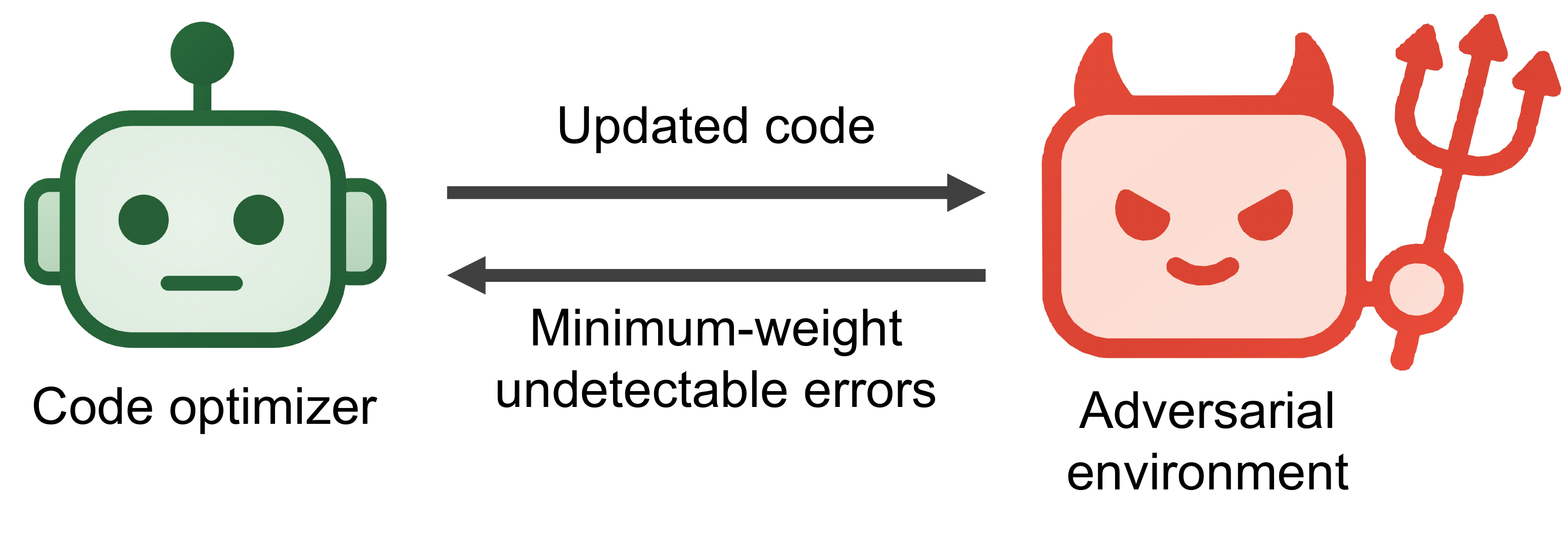}
        }
    \end{minipage}
    \hfill
    \begin{minipage}[c]{0.69\linewidth}
        \vspace{0pt}
        \centering
        \subfloat[One optimization round\label{fig:framework_pipeline}]{\includegraphics[width=\linewidth]{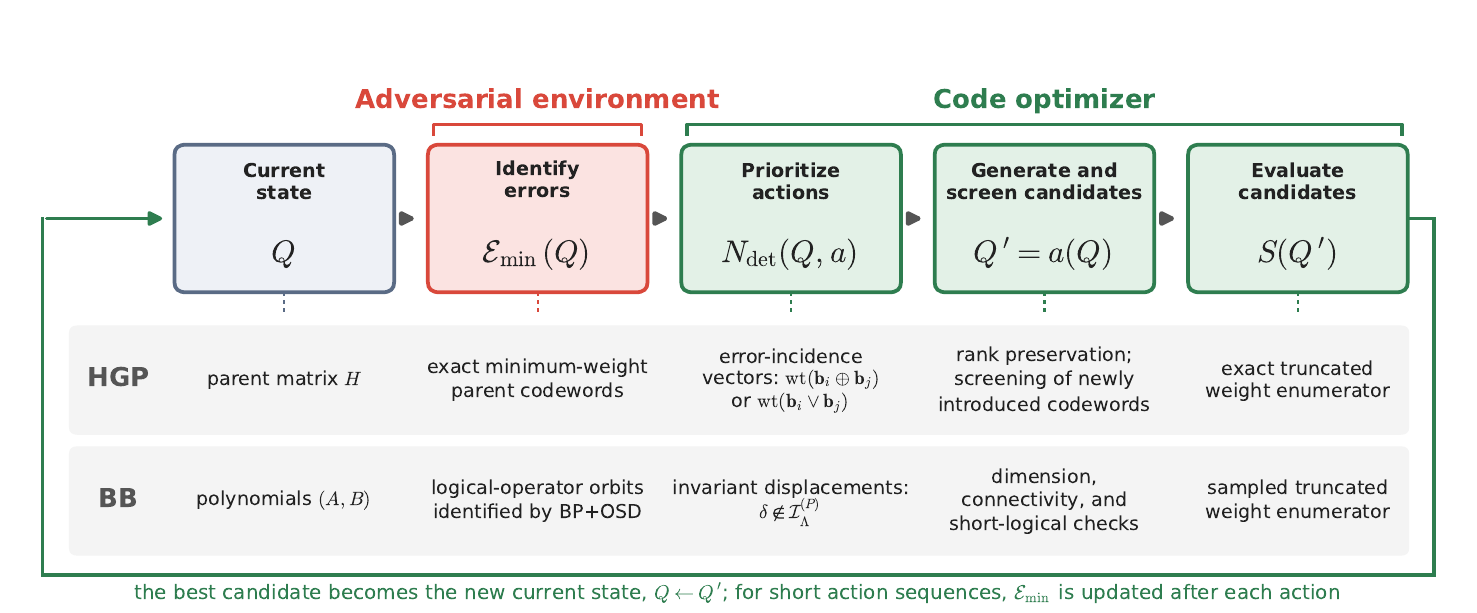}
        }
    \end{minipage}

    \caption{
    \textbf{Adversarial game framework for qLDPC code optimization.}
    (a) The adversarial environment identifies minimum-weight undetectable errors of the current code, and the code optimizer selects modifications to make as many of them detectable as possible. 
    (b) In each optimization round, the environment identifies minimum-weight errors within its search results $\mathcal E_{\min}(Q)$. The optimizer prioritizes actions $a$ by their detection count $N_{\mathrm{det}}(Q,a)$ of Eq.~\eqref{eq:general_coverage}, screens the resulting candidates $Q'=a(Q)$, and evaluates admissible candidates using the truncated weight enumerator score $S(Q')$ of Eq.~\eqref{eq:general_score}. The best candidate becomes the new current code. The bottom rows show the HGP (Sec.~\ref{sec:applying_to_HGP}) and BB (Sec.~\ref{sec:applying_to_BB}) implementations.}
    \label{fig:adversarial_game_illustration}
\end{figure*}

In this work, we propose an adversarial interaction between error identification and code modification. Motivated by the interpretation of the Knill--Laflamme quantum error correction conditions~\cite{knill1997theory} as a requirement to hide encoded quantum information from an adversarial environment~\cite{Kretschmann_2008,B_ny_2010}, and inspired by adversarial learning approaches such as generative adversarial networks~\cite{goodfellow2014generativeadversarialnetworks}, we introduce an \emph{adversarial game framework} for qLDPC code optimization, illustrated in Fig.~\ref{fig:adversarial_game_illustration}.

The framework follows an iterative challenge-response process: an adversarial environment identifies minimum-weight undetectable errors of the current code, and a code optimizer selects modifications that make as many of these errors detectable as possible. Rather than using code distance solely as an objective for evaluating candidate codes, we exploit the supports of identified errors to directly guide the selection of code modifications. Candidate modifications are prioritized according to the number of identified errors they make detectable. As the code changes, the environment identifies new undetectable errors to guide subsequent modifications.

While the identified errors guide the selection of promising code modifications, the resulting codes must still be evaluated to determine whether these modifications actually improve the code. Code distance provides a measure of error-correcting capability, but captures only the minimum weight of nontrivial logical operators. Even after excluding candidates that reduce code distance, the remaining codes can have substantially different low-weight logical-operator distributions and decoding performance. Logical error rate (LER) provides a more direct measure of decoding performance under a specified noise model and decoder, but accurately estimating it through repeated Monte Carlo simulations can be computationally expensive. Weight enumerators characterize the distribution of codewords or logical operators across different weights~\cite{shor1996quantummacwilliamsidentities} and have been used to evaluate and optimize quantum codes~\cite{Su_2025,cao2024quantumlegoexpansionpack}. In particular, Perlin \textit{et al.}~\cite{perlin2026quantumcodesclassicalannealing} employed a cost function based on both code distance and the number of minimum-weight logical operators to guide simulated annealing, and Gu \textit{et al.}~\cite{gu2026scalableneuraldecoderspractical} showed that logical error rates can depend strongly on the distribution of decoder failure patterns across different weights, rather than on code distance alone. Their results further motivate considering low-weight error distributions when evaluating quantum codes. We therefore employ a truncated weight enumerator-based cost function that considers only low-weight contributions, enabling efficient comparison of candidate codes without repeated Monte Carlo LER estimation.

We apply this framework to two qLDPC code families: symmetric HGP codes, constructed from identical classical parity-check matrices $H_1=H_2=H$~\cite{Tillich_2014}, and BB codes~\cite{bbcode}. For HGP codes constructed from a full-row-rank classical parity-check matrix and its self-product, the quantum distance equals the distance of the classical parent code. We identify the complete set of minimum-weight classical codewords and use them to guide Tanner-graph modifications. For BB codes, we instead use the lowest-weight logical operators found through belief propagation with ordered statistics decoding (BP+OSD)~\cite{Panteleev_2021,Roffe_2020} and their translation orbits to guide polynomial modifications. Although the error-identification and code-modification procedures differ between the two families, both implementations use the identified errors to prioritize candidate modifications. For HGP codes, we compute the truncated weight enumerator of the classical parent code exactly, whereas for BB codes, we estimate the truncated weight enumerator of logical operators using sampled operators and their translation orbits. Both approaches provide cost functions for evaluating candidate codes without repeated Monte Carlo LER estimation during optimization.

For both HGP and BB codes, all adversarially optimized codes evaluated under independent bit-flip noise achieve lower logical error rates than their corresponding initial codes. For HGP codes, our numerical results show that the adversarial framework with a truncated weight enumerator-based cost function can increase code distance with short optimization runtimes, as summarized in Table~\ref{tab:hgp_optimization_results}. For example, starting from an initial $[[625,25,6]]$ code, our method increases the code distance from $6$ to $9$ in $3.7$ seconds. In comparison, random walk and simulated annealing searches (as studied in Ref.~\cite{freire2025optimizinghypergraphproductcodes}) using LER as the cost function reached distance $8$ after approximately $40$-$49$ hours. Other examples include increasing the distance from $6$ to $12$ for a $[[1600,64,6]]$ code in $34$ seconds and from $10$ to $14$ for a $[[2500,100,10]]$ code in $59$ seconds. For BB codes, we search over stabilizer weights $6$ and $8$ with block lengths $50\leq n\leq800$ and $15\leq n\leq300$, respectively. The search identifies candidates across a range of block lengths and encoding rates. Representative examples include $[[112,12,8]]$, $[[170,16,\leq10]]$, and $[[340,16,\leq18]]$ for weight-$6$ codes, as well as $[[84,18,7]]$ for weight-$8$ codes. Additional candidates are presented in Tables~\ref{tab:bb_promising_candidates}, \ref{tab:bb_promising_candidates_w8}, and~\ref{tab:bb_promising_candidates_w8_b}.

\section{Preliminaries}
\label{sec:preliminaries}
\subsection{CSS Codes}
An \([[n,k,d]]\) stabilizer code~\cite{gottesman1997stabilizercodesquantumerror} is specified by an Abelian subgroup \(\mathcal{S}\) of the $n$-qubit Pauli group \(\mathcal{P}_n\), such that \(-I\notin\mathcal{S}\). The codespace is the simultaneous $+1$ eigenspace of all elements of the stabilizer group,
\begin{equation}
\mathcal{C}
= \left\{\lvert\psi\rangle: S\lvert\psi\rangle=\lvert\psi\rangle \text{ for all } S\in\mathcal{S}\right\}.
\end{equation}
If \(\mathcal{S}\) has $n-k$ independent generators, then \(\mathcal{C}\) has dimension $2^k$ and encodes $k$ logical qubits.

A Pauli operator represents a nontrivial logical operation if it commutes with every stabilizer but is not equivalent to any element of the stabilizer group. Such operators are represented by $N(\mathcal{S})\setminus\mathcal{S}$, where $N(\mathcal{S})$ denotes the normalizer of the stabilizer group in the Pauli group, with the set difference understood modulo overall phases. The Pauli weight $\operatorname{wt}(P)$ of a Pauli operator $P$ is the number of qubits on which it acts nontrivially, i.e., as $X$, $Y$, or $Z$ rather than the identity. The minimum distance $d$ of the stabilizer code is the minimum Pauli weight of a nontrivial logical operator.

Calderbank--Shor--Steane (CSS)~\cite{Calderbank_1996, 1996} codes are stabilizer codes constructed by two binary parity-check matrices \(H_X\) and \(H_Z\) satisfying \(H_X H_Z^T = 0\; \text{over}\; \mathbb{F}_2\). The rows of \(H_X\) and \(H_Z\) specify the \(X\)- and \(Z\)-type stabilizer generators, respectively. If the code acts on $n$ physical qubits, the number of encoded logical qubits is \(k = n - \operatorname{rank}(H_X)-\operatorname{rank}(H_Z)\).
For a binary matrix $H$, let $\ker(H)$ denote its null space and $\operatorname{row}(H)$ its row space, consisting of all binary linear combinations of its rows. A binary vector $x$ represents a nontrivial $X$-type logical operator when \(x\in\ker(H_Z)\setminus\operatorname{row}(H_X)\), and similarly, a vector $z$ represents a nontrivial $Z$-type logical operator when \(z\in\ker(H_X)\setminus\operatorname{row}(H_Z)\). The Hamming weight $\operatorname{wt}(v)$ of a binary vector $v$ is the number of its nonzero entries. The corresponding $X$- and $Z$-distances are

\begin{subequations}
\begin{align}
d_X&=\min_{x\in\ker(H_Z)\setminus\operatorname{row}(H_X)}\operatorname{wt}(x), \\
d_Z&=\min_{z\in\ker(H_X)\setminus\operatorname{row}(H_Z)}\operatorname{wt}(z),
\end{align}
\label{eq:css_distances}
\end{subequations}
and the quantum-code distance is \(d = \min(d_X,d_Z)\).

Note that the code distance characterizes only the minimum weight of a nontrivial logical operator, not the number of logical operators occurring at that weight or at nearby low weights. This distinction is important for the optimization methods developed below, where the distributions of low-weight logical operators provide additional information beyond the distance alone.

\subsection{Hypergraph Product Codes}
HGP codes construct a CSS quantum code from two classical binary codes \cite{Tillich_2014}. Let \(H_1\) and \(H_2\) be binary parity-check matrices of sizes \(m_1\times n_1\) and \(m_2\times n_2\), respectively. The HGP check matrices are
\begin{subequations}
\begin{align}
H_X &= \left[H_1\otimes I_{n_2}\;\middle|\;I_{m_1}\otimes H_2^T\right],\\
H_Z &= \left[I_{n_1}\otimes H_2\;\middle|\;H_1^T\otimes I_{m_2}\right].
\end{align}
\end{subequations}
Here, $\otimes$ denotes the Kronecker product, and $I_r$ denotes the $r\times r$ identity matrix. The resulting check matrices $H_X$ and $H_Z$ have dimensions $m_1n_2\times(n_1n_2+m_1m_2)$ and $n_1m_2\times(n_1n_2+m_1m_2)$, respectively. The Kronecker-product construction guarantees the commutation condition $H_XH_Z^T=0$, and therefore defines a valid CSS code.

Let $C_i=\ker(H_i)$ have parameters $[n_i,k_i,d_i]$, and let the transpose code $C_i^T=\ker(H_i^T)$ have dimension $k_i^T$ and distance $d_i^T$. We use the convention that the distance of a trivial code containing only the zero codeword is infinite. The resulting HGP code has blocklength $n=n_1n_2+m_1m_2$, encodes $k=k_1k_2+k_1^Tk_2^T$ logical qubits, and satisfies the distance bound
\begin{equation}
    d\geq\min(d_1,d_2,d_1^T,d_2^T).
\end{equation}

For the symmetric construction $H_1=H_2=H$, where $H\in\mathbb F_2^{m_c\times n_c}$ defines a classical code $[n_c,k_c,d_c]$, equality holds in the distance bound whenever the resulting quantum code encodes at least one logical qubit, giving
\begin{equation}
[[n_c^2+m_c^2, k_c^2+(k_c^T)^2, \min(d_c,d_c^T)]].
\end{equation}

In this work, we restrict attention to full-row-rank classical parent matrices $H$ with $k_c>0$. In this case, the transpose code is trivial, so $k_c^T=0$ and $d_c^T=\infty$. The symmetric HGP code therefore has parameters
\begin{equation}
[[n_c^2+m_c^2,\, (n_c-m_c)^2,\, d_c]].
\end{equation}

This relation allows us to optimize the quantum code by modifying the smaller classical parent matrix $H$, rather than directly modifying the much larger quantum check matrices $H_X$ and $H_Z$. As long as full row rank is preserved, increasing the distance of the parent code directly increases the distance of the resulting quantum code.

\subsection{Bivariate Bicycle Codes}
\label{sec:bb_background}

BB codes~\cite{bbcode,eberhardt2024logicaloperatorsfoldtransversalgates} form a family of CSS quantum LDPC codes defined using cyclic translations on a periodic $\ell\times m$ lattice \(\mathbb{Z}_{\ell}\times\mathbb{Z}_{m}\). Each lattice position is labeled by a pair
\[
(i,j)\in\mathbb{Z}_{\ell}\times\mathbb{Z}_{m}.
\]

To represent translations along the two periodic directions, we define the cyclic-shift matrix $S_r$ by
\begin{equation}
(S_r)_{i,j}=
    \begin{cases}
    1, & j=i+1\pmod r,\\
    0, & \text{otherwise}.
    \end{cases}
\end{equation}
We then define
\begin{equation}
    x=S_\ell\otimes I_m,
    \qquad
    y=I_\ell\otimes S_m.
\end{equation}
The matrices $x$ and $y$ implement cyclic translations along the two directions of the lattice. They commute and satisfy
\begin{equation}
    xy=yx, \quad x^\ell=y^m=I_{\ell m}.
\end{equation}

Consequently, each monomial $x^iy^j$ represents a translation by $i$ and $j$ positions along the two directions of the periodic lattice, and polynomials in $x$ and $y$ represent sums of such translations over $\mathbb{F}_2$. Since $x^\ell=y^m=I_{\ell m}$, the exponents are taken modulo $\ell$ and $m$, respectively.

A BB code is specified by two sparse polynomials $a(x,y)$ and $b(x,y)$, represented by the $\ell m\times\ell m$ binary matrices
\begin{equation}
    A=a(x,y),
    \qquad
    B=b(x,y).
\end{equation}
In this work, we consider BB constructions in which each polynomial contains $t$ distinct monomials, resulting in stabilizer check weight $2t$:
\begin{equation}
A=\sum_{i=1}^{t}A_i,
\qquad
B=\sum_{i=1}^{t}B_i,
\end{equation}
where each $A_i$ and $B_i$ is a monomial in $x$ and $y$, and therefore represents a permutation matrix.

The corresponding CSS check matrices are
\begin{equation}
    H_X=[A\mid B],
    \qquad
    H_Z=[B^T\mid A^T].
    \label{eq:bb_checks}
\end{equation}
Since $A$ and $B$ are polynomials in the commuting matrices
$x$ and $y$, we have $AB=BA$. Therefore, \(H_X H_Z^T = AB + BA = 0\) over $\mathbb{F}_2$, satisfying the CSS commutation condition.

The code contains two data-qubit registers, denoted $L$ and $R$, each containing $\ell m$ qubits indexed by the lattice. Hence the blocklength is \(n=2\ell m\).
For BB codes~\cite{bbcode},
\begin{equation}
    \operatorname{rank}(H_X)=\operatorname{rank}(H_Z),
\end{equation}
and the number of encoded logical qubits can be written as
\begin{equation}
    k = n -\operatorname{rank}(H_X)-\operatorname{rank}(H_Z)
    = 2\dim\!\left(\ker A\cap\ker B\right).
    \label{eq:bb_dimension}
\end{equation}
Here, $\ker A\cap\ker B$ denotes the common null space of $A$ and $B$.

As shown in Lemma~1 of Ref.~\cite{bbcode}, BB codes have equal \(X\)- and \(Z\)-distances due to a symmetry that exchanges the two types of logical operators while preserving their weights.

\section{Adversarial Game Framework for qLDPC Code Optimization}
\label{sec:general_framework}
We now describe the adversarial game framework through three steps: identifying minimum-weight undetectable errors, prioritizing code modifications according to the errors they make detectable, and evaluating the resulting codes. Unlike the multi-objective game formulation of Ref.~\cite{guerrero2026gametheoreticdiscoveryquantumerrorcorrecting}, our framework uses adversarial interactions to guide the search for better codes rather than seeking a Nash equilibrium among competing code design objectives. The framework is then applied to HGP and BB codes in Secs.~\ref{sec:applying_to_HGP} and~\ref{sec:applying_to_BB}, respectively.

\subsection{Identifying Minimum-Weight Undetectable Errors}
\label{sec:general_error_identification}

Let $Q$ denote the current code design state. For symmetric HGP codes, $Q=H$ is the classical parent parity-check matrix, whereas for BB codes, $Q=(A,B)$ is the pair of binary matrices representing the defining polynomials. Let $\mathcal E(Q)$ denote the set of low-weight undetectable errors identified by the adversarial environment.

The identified errors depend on the code family. For HGP codes, they are nonzero classical parent codewords with zero syndrome under $H$. For BB codes, they are nontrivial pure-$X$ and pure-$Z$ logical operators identified through BP+OSD, with one representative retained from each distinct translation orbit. The relevant low-weight parent codewords are identified exactly for HGP codes, whereas BP+OSD may identify only a subset of the low-weight logical operators for BB codes.

For each weight $w$, define
\begin{equation}
    \mathcal E_w(Q) = \{e\in\mathcal E(Q):\wt(e)=w\}.
    \label{eq:general_error_set}
\end{equation}
Here, $\wt(e)$ denotes the Hamming weight of a classical parent codeword for HGP codes and the Pauli weight of a logical operator for BB codes.

Assuming $\mathcal E(Q)$ is nonempty, we define the minimum identified weight and the corresponding set of undetectable errors as
\begin{equation}
\begin{aligned}
d_{\mathrm{obs}}(Q) &=\min \{w:\mathcal E_w(Q)\neq\emptyset\},\\
\mathcal E_{\min}(Q) &=\mathcal E_{d_{\mathrm{obs}}(Q)}(Q).
\end{aligned}
\label{eq:general_active_set}
\end{equation}
The subscript $\mathrm{obs}$ denotes ``observed'', since the minimum identified weight may be larger than the true code distance. For the full-row-rank symmetric HGP codes considered here, the minimum-weight parent codewords are identified exactly, so $d_{\mathrm{obs}}(H)$ equals the quantum distance. For BB codes, $d_{\mathrm{obs}}(Q)$ is the smallest logical-operator weight found by BP+OSD and provides an upper bound on the true quantum distance.

\subsection{Error-Guided Code Modifications}
\label{sec:general_coverage}
Let $\mathcal A(Q)$ denote the set of candidate modifications of the current code design state, where the allowed modifications depend on the code family. An action $a\in\mathcal A(Q)$ transforms the current state $Q$ into a modified state $Q'=a(Q)$. For an identified error $e$, let $\sigma_Q(e)$ denote its syndrome: $He$ for HGP codes, and $H_Ze$ or $H_Xe$ for $X$-type or $Z$-type errors in BB codes, respectively. By construction, $\sigma_Q(e)=0$ for every $e\in\mathcal E(Q)$.

We quantify the effect of an action by the number of currently identified minimum-weight errors that become detectable:
\begin{equation}
    N_{\mathrm{det}}(Q,a) = \sum_{e\in\mathcal E_{\min}(Q)}
    \mathbf 1\!\left[
        \sigma_{a(Q)}(e)\neq0
    \right].
    \label{eq:general_coverage}
\end{equation}
Here, $\mathbf 1[\cdot]$ denotes the indicator function. For HGP codes, $N_{\mathrm{det}}$ counts the number of identified parent codewords made detectable by the modification. For BB codes, it counts the number of identified logical-operator translation orbits made detectable, since the modifications preserve the translation symmetry.

The optimizer prioritizes modifications with larger $N_{\mathrm{det}}(Q,a)$, favoring actions that make more of the identified minimum-weight errors detectable. However, making previously identified errors detectable does not guarantee an increase in distance, since new low-weight undetectable errors may appear after a modification. The resulting code must therefore be reevaluated before accepting the modification.

\subsection{Weight Enumerator-Based Evaluation}
\label{sec:general_ranking}
Even when candidate codes have the same minimum distance, their distributions of undetectable errors across different weights may differ. To distinguish these candidates, we use a truncated weight enumerator that accounts for the multiplicities of low-weight errors.

Let $\mu_Q(e)$ denote the multiplicity of an identified representative error $e$. For HGP codes, each codeword is counted individually, so $\mu_Q(e)=1$. For BB codes, each identified logical operator represents a translation orbit, and $\mu_Q(e)$ is the number of distinct operators in that orbit. For each weight $w$, we define the weight enumerator coefficient
\begin{equation}
\widehat A_w(Q) = \sum_{e\in\mathcal E_w(Q)}\mu_Q(e).
\label{eq:general_multiplicity}
\end{equation}

We evaluate the truncated weight enumerator using a fixed hyperparameter $0<\gamma<1$ and define the cost function
\begin{equation}
S(Q)= \sum_{w=1}^{W_{\max}} \widehat A_w(Q)\gamma^{w-W_{\max}}.
\label{eq:general_score}
\end{equation}
The exponent is normalized relative to $W_{\max}$, so a codeword of weight $W_{\max}$ contributes one unit to the score. Since $0<\gamma<1$, lower-weight errors receive larger weights, and minimizing $S(Q)$ favors codes with fewer low-weight undetectable errors.

For HGP codes, the truncated codeword weight enumerator is computed exactly within the chosen cutoff. For BB codes, the weight enumerator is approximated using logical operators identified through BP+OSD and their translation orbits, and may omit low-weight logical operators not found during sampling. The cost function is used to compare candidate codes rather than to directly predict their logical error rates.

In each optimization round, the optimizer uses $N_{\mathrm{det}}(Q,a)$ to prioritize candidate modifications. The resulting codes are checked against the constraints specified for each code family, and those satisfying the constraints are evaluated using $S(Q')$. The selected candidate becomes the new current state, and the adversarial environment identifies new undetectable errors to guide subsequent modifications. Short sequences of modifications may also be considered when a single modification is insufficient. The family-specific actions, constraints, and optimization procedures are described in the following sections.

\section{Applying to HGP Codes}
\label{sec:applying_to_HGP}

For the HGP implementation, we restrict attention to symmetric HGP codes constructed from a full-row-rank classical parent parity-check matrix $H\in\mathbb F_2^{m_c\times n_c}$. As shown in Sec.~\ref{sec:preliminaries}, the quantum distance equals the minimum distance $d_c$ of the classical code. The adversarial environment identifies the complete set of minimum-weight nonzero codewords,
\begin{equation}
\mathcal E_{\min}(H) = \{x\in\ker(H)\setminus\{0\}:\wt(x)=d_c\}.
\label{eq:minimum_weight_codewords}
\end{equation}
Although these classical codewords do not enumerate all nontrivial logical operators of the HGP code, each minimum-weight codeword can be lifted to a nontrivial logical operator of the same weight. Since these codewords are identified exhaustively, $d_{\mathrm{obs}}(H)=d_c$, providing a direct basis for optimizing the quantum distance.

However, eliminating existing minimum-weight codewords does not guarantee a distance improvement, since modifications may introduce new codewords of equal or lower weight. Because we preserve $\operatorname{rank}(H)$ throughout optimization, the parent-code dimension $k_{\mathrm c}=n_{\mathrm c}-\operatorname{rank}(H)$ and the total number of parent codewords $2^{k_{\mathrm c}}$ remain unchanged. Our goal is therefore to shift the codeword weight distribution toward higher Hamming weights by reducing the number of low-weight codewords while avoiding the introduction of new codewords at or below the current minimum distance. In particular, increasing the distance from $d$ requires making all existing weight-$d$ codewords detectable without introducing any new codewords of weight at most $d$. This motivates prioritizing modifications using $N_{\mathrm{det}}(H,a)$ and evaluating the resulting codes using $S(H)$, as defined in Sec.~\ref{sec:general_framework}.

\subsection{Tanner-Graph Modifications and Detection Count}
\label{sec:hgp_action}
\begin{figure}[h]
    \centering

    \subfloat[Tanner graph of the \lbrack7,4,3\rbrack\;Hamming code
    \label{fig:hamming_tanner_plain}]{
        \includegraphics[width=0.95\linewidth]{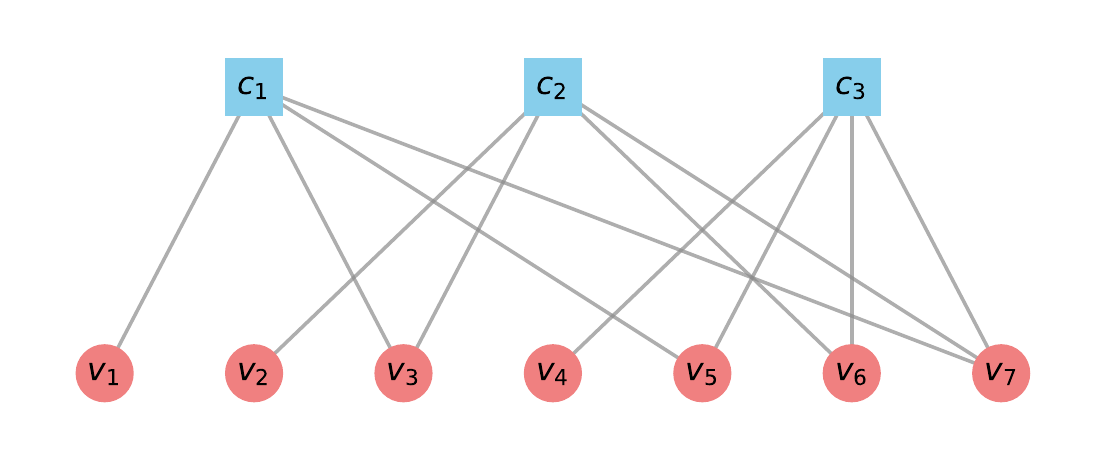}
    }

    \subfloat[Example of a clean-swap action
    \label{fig:hamming_tanner_action}]{
        \includegraphics[width=0.95\linewidth]{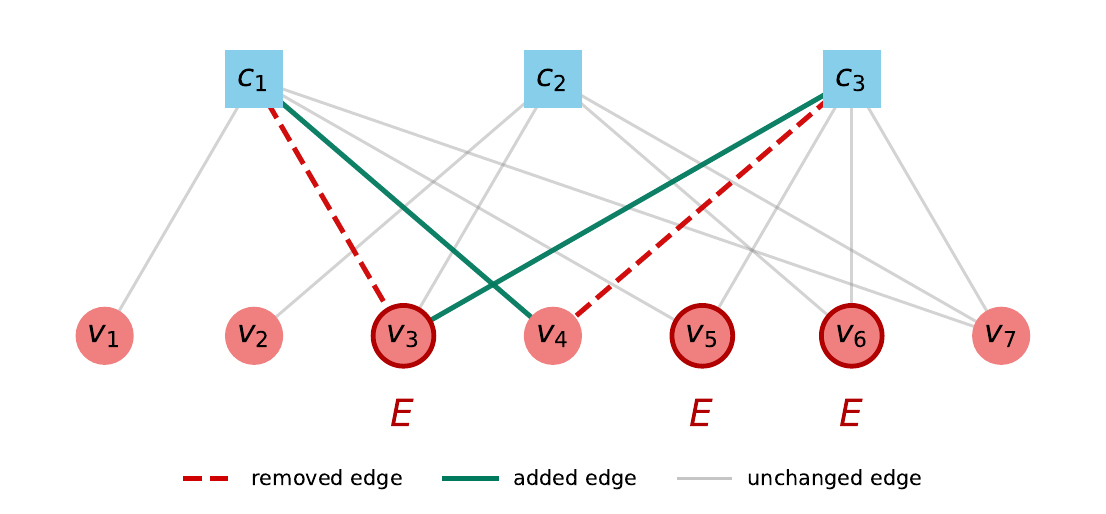}
    }
    
    \caption{
    \textbf{Tanner-graph representation and \emph{clean-swap} modification of the classical $[7,4,3]$ Hamming code.}
    (a) Tanner graph with variable nodes $v_1,\ldots,v_7$ and check nodes $c_1,c_2,c_3$.
    (b) A \emph{clean-swap} action involving the minimum-weight codeword with support $\Omega=\{v_3,v_5,v_6\}$, indicated by the outlined variable nodes. The edges $(c_1,v_3)$ and $(c_3,v_4)$ are removed (dashed red), and the crossed edges $(c_1,v_4)$ and $(c_3,v_3)$ are added (solid green). The modification makes the previously undetectable codeword detectable.
    }
    \label{fig:hamming_tanner}
\end{figure}

A binary parity-check matrix \(H\in\mathbb F_2^{m\times n}\) can be represented by a Tanner graph containing variable nodes \(v_1,\ldots,v_n\) and check nodes \(c_1,\ldots,c_m\) with an edge $(c_i,v_j)$ whenever \(H_{ij}=1\). Fig.~\ref{fig:hamming_tanner_plain} shows the Tanner graph of the classical $[7,4,3]$ Hamming code as an example.

Following the Tanner-graph edge-swapping approach of Freire \textit{et al.}~\cite{freire2025optimizinghypergraphproductcodes}, we consider two types of modifications. A \emph{clean swap} selects two existing edges $(c_a,v_i)$ and $(c_b,v_j)$, with $a\neq b$ and $i\neq j$, and replaces them with the crossed edges $(c_a,v_j)$ and $(c_b,v_i)$, provided neither crossed edge already exists. This operation preserves both row and column degrees. When exactly one crossed edge already exists, we consider a \emph{swap-remove} action, in which the two original edges are removed and only the absent crossed edge is added. Unlike a clean swap, this operation decreases the total number of edges by one and does not preserve the degree sequence.

For a \emph{clean swap}, the modified parity-check matrix can be written as
\begin{equation}
H'=H+(\mathbf e_a+\mathbf e_b)
      (\mathbf e_i+\mathbf e_j)^T,
\label{eq:hgp_edge_swap}
\end{equation}
where $\mathbf e_a,\mathbf e_b$ and $\mathbf e_i,\mathbf e_j$ are standard basis vectors of the check and variable spaces, respectively.

Consider any $x\in\mathcal E_{\min}(H)$, and let $\Omega=\supp(x)$ denote its support. Since $Hx=0$, every check node has an even overlap with $\Omega$. After a clean swap, the syndrome becomes
\begin{equation}
H'x=(x_i\oplus x_j)(\mathbf e_a+\mathbf e_b).
\label{eq:hgp_swap_syndrome}
\end{equation}
Thus, the codeword becomes detectable if exactly one of the selected variable nodes belongs to $\Omega$.

Fig.~\ref{fig:hamming_tanner} illustrates this condition for the classical $[7,4,3]$ Hamming code. Consider the minimum-weight codeword
\[
x=(0,0,1,0,1,1,0)^T,
\qquad
\Omega=\{v_3,v_5,v_6\}.
\]
Our goal is to modify the Tanner graph so that at least one check node has an odd overlap with $\Omega$, making $x$ detectable. We select the edges $(c_1,v_3)$ and $(c_3,v_4)$ and perform a clean swap. Since $x_3=1$ and $x_4=0$, we have $x_3\oplus x_4=1$. By
Eq.~\eqref{eq:hgp_swap_syndrome},
\[
H'x=\mathbf e_1+\mathbf e_3
=(1,0,1)^T\neq0.
\]

\paragraph*{Action generation.}
The previous example illustrates how a clean swap makes an individual minimum-weight parent codeword detectable. However, optimizing the code distance requires considering the complete set of minimum-weight codewords rather than a single one. We therefore use $\mathcal E_{\min}(H)=\{x^{(1)},\ldots,x^{(T)}\}$, where $T=|\mathcal E_{\min}(H)|$, to guide the selection of Tanner-graph modifications. For each variable node $v_i$, we define its \emph{error-incidence vector}
\begin{equation}
\mathbf b_i = \left(x_i^{(1)},\ldots,x_i^{(T)}\right)^T \in\mathbb F_2^T.
\label{eq:hgp_error_incidence}
\end{equation}
Each entry indicates whether the corresponding minimum-weight parent codeword contains $v_i$ in its support.

Using the general detection count $N_{\mathrm{det}}(H,a)$ from Eq.~\eqref{eq:general_coverage}, we obtain
\begin{equation}
N_{\mathrm{det}}(H,a) = 
\begin{cases}
    \wt(\mathbf b_i\oplus\mathbf b_j), & \text{clean swap},\\
    \wt(\mathbf b_i\lor\mathbf b_j), & \text{swap-remove},
\end{cases}
\label{eq:hgp_detection_count}
\end{equation}
where $\lor$ denotes elementwise logical OR. For a clean swap, a codeword becomes detectable when exactly one endpoint belongs to its support. For a \emph{swap-remove} action, it becomes detectable when at least one endpoint belongs to its support. In particular, a valid clean swap between variable nodes with complementary incidence vectors makes all $T$ minimum-weight codewords detectable.

We therefore prioritize variable-node pairs with large detection counts. Since these counts depend only on the error-incidence vectors, nodes with identical incidence vectors can be grouped, allowing the same count to be reused across multiple endpoint pairs. Valid Tanner-graph modifications are generated from the corresponding edge pairs, and only a limited number of promising candidates undergo the more expensive truncated weight enumerator evaluation. The syndrome derivations and computational cost of the detection-count calculations are detailed in Appendix~\ref{app:hgp_actions}.

\subsection{Weight Enumerator-Based Evaluation and Iterative Optimization}
\label{sec:hgp_score}
For symmetric HGP codes with full-row-rank parent matrices, the weight enumerator coefficient defined in Eq.~\eqref{eq:general_multiplicity} becomes
\begin{equation}
\widehat A_w(H) = \left|\left\{x\in\ker(H)\setminus\{0\}: \wt(x)=w\right\}\right|.
\label{eq:hgp_weight_multiplicity}
\end{equation}
We compute these coefficients exactly up to a cutoff $W_{\max}$, using the enumeration procedure described in
Appendix~\ref{sec:hgp_exact_enumeration}. The resulting score $S(H)$, defined in Eq.~\eqref{eq:general_score}, accounts for the multiplicities of low-weight codewords and allows us to compare codes even when their minimum distances are equal.

We select promising Tanner-graph modifications using their detection counts $N_{\mathrm{det}}(H,a)$ and construct candidate matrices $H'=a(H)$. We retain only candidates that preserve $\operatorname{rank}(H)$, ensuring that the number of encoded logical qubits remains unchanged. Because modifications may introduce new low-weight codewords, we screen candidates for reductions below the prescribed distance floor. The conditions for identifying newly introduced codewords are derived in Appendix~\ref{app:hgp_coset}. Candidates satisfying these constraints are then evaluated using the truncated weight enumerator score $S(H')$.

Since a single modification may be insufficient to improve the distance, we explore short sequences of modifications using a beam search with limited depth. At each search depth, we retain at most a fixed number of promising candidate matrices for further exploration. For each retained matrix $H'$, the adversarial environment updates $\mathcal E_{\min}(H')$, allowing subsequent modifications to respond to the new set of minimum-weight codewords.

At the end of each search round, we select the terminal candidate with the lowest weight enumerator score, using the number of original minimum-weight codewords made detectable as a secondary criterion. The selected candidate becomes the starting point for the next round if it increases the minimum distance, reduces the minimum-weight multiplicity at unchanged distance, or improves the weight enumerator score when both quantities remain unchanged. Otherwise, the search terminates. The detailed ranking criteria and beam-search procedure are described in Appendix~\ref{app:hgp_search}.

\section{Applying to BB Codes}
\label{sec:applying_to_BB}

We next apply the framework of Sec.~\ref{sec:general_framework} to BB codes, whose design state $Q=(A,B)$ consists of two binary matrices representing the defining polynomials. Unlike symmetric HGP codes, for which minimum-weight classical codewords are identified exactly, BB codes are optimized using the lowest-weight logical operators identified through BP+OSD. We exploit the translation symmetry of BB codes to group these operators into orbits and guide polynomial modifications.

In the HGP experiments, we selected previously studied codes as starting points to benchmark our method against earlier results. Evaluating the method’s performance on BB codes also requires identifying generic starting codes. To do this, we generate initial codes by randomly sampling fixed-weight polynomial pairs over lattice dimensions $(\ell,m)$. For each candidate, we compute the number of encoded logical qubits $k$ using Eq.~\eqref{eq:bb_dimension} and apply connectivity and dimension constraints. We group candidates by their number of encoded logical qubits, remove symmetry-equivalent polynomial descriptions, and select initial codes for further optimization. We then apply the adversarial framework to the selected initial codes. Details of initial code generation and selection are provided in Appendix~\ref{app:bb_initial_codes}.

\subsection{Polynomial Modifications and Detection Count}
\label{sec:polynomial_modifications}

\begin{figure*}[tp]
    \centering
    \subfloat[Monomial replacement $P_u=y\to P_{u+\delta}=x^{3}y$ in $A$
    \label{fig:bb_move_action}]{
        \includegraphics[width=0.78\linewidth]{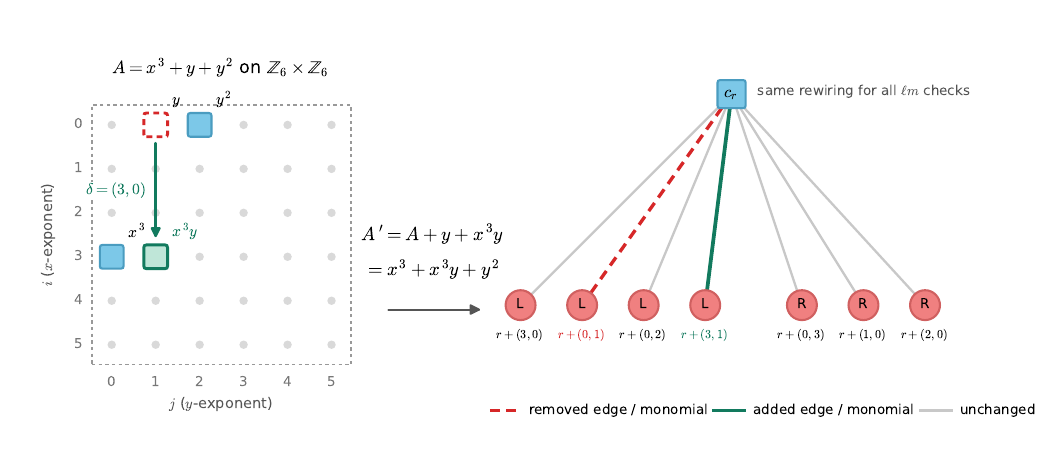}
    }
    
    \subfloat[Detection condition
    \label{fig:bb_move_detection}]{
        \includegraphics[width=0.78\linewidth]{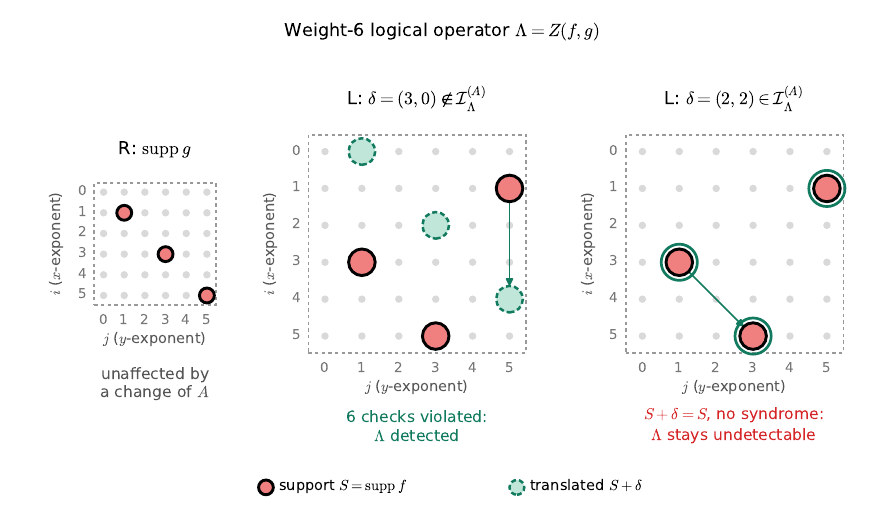}
    }
    \caption{\textbf{Monomial replacement and detectability in a BB code.}
    (a) Replacing $P_u=y$ by $P_{u+\delta}=x^3y$ ($\delta=(3,0)$) in $A=x^3+y+y^2$ of the $[[72,12,6]]$ BB code ($\ell=m=6$, $B=y^3+x+x^2$); $k$ is preserved. Every $X$ check $c_r$ loses its edge to the $L$ qubit at $r+(0,1)$ (dashed red) and gains one to the $L$ qubit at $r+(3,1)$ (solid green).
    (b) A weight-$6$ $Z$-logical operator $\Lambda=Z(f,g)$ with $\supp f=\{(1,5),(3,1),(5,3)\}$ and $\supp g=\{(1,1),(3,3),(5,5)\}$; only its relevant support $S=\supp f$ on the $L$ register is affected by changing $A$. $\delta=(3,0)\notin\mathcal I_\Lambda^{(A)}$ moves $S$ off itself, so $\Lambda$ becomes detectable, whereas $\delta=(2,2)\in\mathcal I_\Lambda^{(A)}$ leaves $S$ invariant and $\Lambda$ undetectable. Lattice coordinates label monomial exponents in (a) and physical support positions in (b).
    }
    \label{fig:bb_move}
\end{figure*}

We modify BB codes by replacing monomials in their defining polynomials. Let $u=(u_x,u_y)\in\mathbb Z_\ell\times\mathbb Z_m$ denote a lattice position, and let $P_u=x^{u_x}y^{u_y}$ be the corresponding monomial. For either $P\in\{A,B\}$, an action replaces an existing monomial $P_u$ with $P_{u+\delta}$, where $\delta=(\delta_x,\delta_y)\neq(0,0)$ is a relative displacement. We require that $P_u$ is present in $P$ and $P_{u+\delta}$ is absent, so the polynomial weight remains unchanged. The modified polynomial is
\begin{equation}
P'=P+P_u+P_{u+\delta}
=P+P_u(1+x^{\delta_x}y^{\delta_y}),
\label{eq:bb_concrete_update}
\end{equation}
where addition is over $\mathbb F_2$ and exponents are taken modulo $(\ell,m)$.

Let $\Lambda=X(f,g)$ or $Z(f,g)$ denote an identified logical operator, where $f,g\in\mathbb F_2^{\ell m}$ describe its supports on the $L$ and $R$ qubit registers, respectively. The component affected by a polynomial modification depends on the logical-operator type and whether $A$ or $B$ is modified.

For example, consider a $Z$-logical operator $\Lambda=Z(f,g)$ satisfying $Af+Bg=0$. After modifying $A$, its syndrome becomes
\begin{equation}
\begin{aligned}
A'f+Bg
&=(A+P_u+P_{u+\delta})f+Bg\\
&=P_u(1+x^{\delta_x}y^{\delta_y})f.
\end{aligned}
\label{eq:bb_modified_syndrome}
\end{equation}
Since $P_u$ is invertible, the modified syndrome is nonzero precisely when the relative displacement changes the support of $f$.

For an identified logical operator $\Lambda$ and a modified polynomial $P$, let $S_\Lambda^{(P)}$ denote the support of the component affected by modifying $P$. For a $Z$-logical operator $Z(f,g)$, this is $\supp(f)$ when modifying $A$ and $\supp(g)$ when modifying $B$. For an $X$-logical operator $X(f,g)$, the corresponding supports are $\supp(g)$ for $A$ and $\supp(f)$ for $B$.

We define the invariant-displacement set
\begin{equation}
\mathcal I_\Lambda^{(P)} = \left\{\delta\in\mathbb Z_\ell\times\mathbb Z_m: S_\Lambda^{(P)}+\delta=S_\Lambda^{(P)}\right\},
\label{eq:bb_invariant_shifts}
\end{equation}
where $S+\delta$ denotes translation of every position in $S$ by $\delta$, modulo $(\ell,m)$. A valid single-monomial replacement makes $\Lambda$ detectable if and only if $\delta\notin\mathcal I_\Lambda^{(P)}$.

Figure~\ref{fig:bb_move} illustrates a monomial replacement using the $[[72,12,6]]$ BB code with $\ell=m=6$, $A=x^3+y+y^2$, and $B=y^3+x+x^2$. We replace $y$ in $A$ with $x^3y$, corresponding to $u=(0,1)$ and $\delta=(3,0)$. This replacement preserves the polynomial weight and modifies the corresponding edges of every $X$-check node.

Consider the weight-$6$ logical operator $\Lambda=Z(f,g)$ shown in Fig.~\ref{fig:bb_move}, whose support affected by modifying $A$ is
\[
S_\Lambda^{(A)} = \{(1,5),(3,1),(5,3)\}.
\]
For $\delta=(3,0)$, the translated support is disjoint from the original support. Consequently, the modified syndrome has weight six, making $\Lambda$ detectable. In contrast, $\delta=(2,2)$ leaves the support unchanged, so $\Lambda$ remains undetectable. Thus, the detection condition depends on the relative displacement rather than the original monomial position.

Because BB codes are translation invariant, the identified logical operators can be grouped into translation orbits. The detection condition is identical for all translated copies of an operator, so one representative is sufficient to determine whether the entire orbit becomes detectable. Therefore, for a valid single-monomial action $a=(P,u,\delta)$, the detection count of Eq.~\eqref{eq:general_coverage} becomes
\begin{equation}
N_{\mathrm{det}}(Q,a) = \sum_{\Lambda\in\mathcal E_{\min}(Q)}
\mathbf1\!\left[\delta\notin\mathcal I_\Lambda^{(P)}\right].
\label{eq:bb_shift_coverage}
\end{equation}
This count depends only on the modified polynomial and relative displacement, rather than the absolute monomial position $u$.

If no suitable single-monomial replacement is found, the optimizer also considers pairs of replacements, either within the same polynomial or across both polynomials. For these actions, the syndrome changes of the individual replacements are added over $\mathbb F_2$ to calculate their combined detection count, accounting for possible cancellation.

\paragraph*{Action generation.}
We prioritize polynomial displacement pairs \((P,\delta)\) according to how many of the identified minimum-weight logical-operator orbits they make detectable. Additional low-weight orbit coverage is used to distinguish actions with equal minimum-weight detection counts. Relative displacements are grouped according to their detection counts, and the highest-coverage group is considered first. For each selected displacement, we generate valid monomial replacements and screen the resulting codes using exact dimension and connectivity checks before performing decoder-based evaluation.

Efficient invariant-displacement screening and the calculation of joint detection counts are detailed in Appendix~\ref{app:bb_shift_details}.

\subsection{Sampled Weight Enumerator Evaluation and Iterative Optimization}
\label{sec:bb_logical_orbits}

For a BB code $Q=(A,B)$, the adversarial environment identifies low-weight nontrivial $X$- and $Z$-logical operators using constrained BP+OSD probes. For example, a $Z$-logical operator $z$ is sought under the constraints
\begin{equation}
H_Xz=0,\qquad \eta_X^Tz=1,
\label{eq:bb_constrained_probe}
\end{equation}
where $\eta_X$ represents a nontrivial $X$-logical operator. The first constraint requires $z$ to have zero syndrome. The second requires $z$ to anticommute with $\eta_X$, excluding $Z$-stabilizers and ensuring that any solution is a nontrivial logical operator. An analogous procedure identifies $X$-logical operators.

We define $d_{\mathrm{BP}}$ as the smallest weight among the identified nontrivial logical operators. In the notation of Sec.~\ref{sec:general_framework}, $d_{\mathrm{obs}}(Q)=d_{\mathrm{BP}}$. Computing the exact minimum distance of a general quantum stabilizer code is NP-hard~\cite{Kapshikar_2023}, motivating the development of heuristic distance-finding methods, such as randomized search~\cite{Pryadko_2022}. Because BP+OSD is heuristic, the observed distance is an upper bound on the true quantum distance rather than an exact distance measurement. Recent work by Rowshan and Devitt~\cite{rowshan2026logicaloperatordecompositiondistance} developed an algebraic decomposition and a translation-anchored search for exact distance analysis of BB codes, including enumeration of minimum-weight logical operators. Such methods provide complementary approaches to distance verification, whereas our optimization uses BP+OSD sampling to identify low-weight logical operators efficiently.

To evaluate the sampled weight enumerator, we retain one representative of each distinct sampled translation orbit. For an identified logical operator $\Lambda$, let $\mathcal O_{\mathrm{tr}}(\Lambda)$ denote its translation orbit. The multiplicity in Eq.~\eqref{eq:general_multiplicity} then becomes
\begin{equation}
\widehat A_w(Q) = \sum_{\Lambda\in\mathcal E_w(Q)}|\mathcal O_{\mathrm{tr}}(\Lambda)|.
\label{eq:bb_orbit_multiplicity}
\end{equation}
The resulting weight enumerator score $S(Q)$, defined in Eq.~\eqref{eq:general_score}, evaluates the weights and multiplicities of the identified logical-operator orbits. Unlike the exact HGP codeword weight enumerator, the BB weight enumerator is obtained through finite sampling and may not include all low-weight logical operators. The polynomial representation and translation-orbit construction are detailed in Appendix~\ref{sec:BB_algebra_logical_representation}.

Candidate modifications are grouped according to their detection counts and considered in descending order of $N_{\mathrm{det}}(Q,a)$. For each selected action $a$, we construct the candidate polynomial pair $Q'=a(Q)$ and check its number of encoded logical qubits $k$ and connectivity. Unlike the HGP search, the BB optimizer may allow the number of encoded logical qubits to change, provided the prescribed minimum dimension or rate constraint remains satisfied.

Candidates passing these initial checks undergo exact short-logical checks followed by staged BP+OSD evaluation. We first use a limited number of probes to screen candidates and allocate progressively larger probe budgets to promising ones. Previously identified logical operators are retained in an archive and revalidated against each modified code. The valid archived operators are combined with newly identified operators to update the sampled truncated weight enumerator and compute $S(Q')$. If no admissible candidate is found in the current group, the search proceeds to the next group.

We apply the adversarial framework by exploring short sequences of polynomial modifications. After each accepted modification, the adversarial environment updates the minimum-weight identified logical-operator orbits to guide subsequent actions. Intermediate modifications may be accepted without immediately improving the best observed distance, subject to the admissibility constraints. The best code encountered during optimization is maintained separately, with preference given to larger observed distance and then a lower sampled weight enumerator score.

Details of constrained BP+OSD probing, staged evaluation, and archived-operator validation are provided in Appendix~\ref{app:bb_bposd_details}. The iterative polynomial optimization procedure and its admissibility criteria
are described in Appendix~\ref{app:bb_algorithm}.

\section{Numerical Results}
\label{sec:numerical_results}

\subsection{HGP Code Optimization}

\subsubsection{Optimization Setup}

We evaluate the proposed adversarial search on symmetric HGP codes constructed from full-row-rank classical parity-check matrices generated using progressive edge growth (PEG)~\cite{1377521} as the initial codes. The benchmark set includes six codes with an encoding rate of $4\%$ and two higher-rate codes. The initial classical codes and corresponding HGP parameters are listed in Table~\ref{tab:initial_codes}.

All experiments employ \emph{clean-swap} and \emph{swap-remove} actions, with a maximum action-sequence length $L=3$, beam width $B=8$ for intermediate candidates, outer beam width $R=1$, and at most $10$ outer search rounds. We reject modifications that change the rank of the parent matrix, preserving the number of encoded logical qubits.

For each intermediate candidate, we retain at most $M_{\mathrm{act}}=128$ error-guided actions, except for the $[[2500,100]]$, $[[1224,144]]$, and $[[1125,225]]$ benchmarks, where $M_{\mathrm{act}}=256$. We use a weight cutoff $W_{\max}=18$ and the truncated weight enumerator score $S(H)$ of Eq.~\eqref{eq:general_score}, with $\gamma=0.0034$.

The weighting parameter $\gamma$ controls the relative contributions of codewords at different weights. Its choice is motivated by the independent depolarizing noise model, under which a particular Pauli error of weight $w$ occurs with probability $(p_0/3)^w(1-p_0)^{n-w}$, where $p_0$ is the physical error probability. Increasing the error weight by one reduces this probability by a factor of $(p_0/3)/(1-p_0)$. Setting $p_0=0.01$ gives $\gamma\approx0.0034$. We use this ratio as a heuristic for weighting classical parent codewords, rather than as a direct estimate of the logical error rate.

\subsubsection{Distance and Weight Enumerator Improvement}

Table~\ref{tab:hgp_optimization_results} summarizes the HGP optimization results. The proposed method increases the quantum distance for seven of the eight benchmark codes while preserving the number of encoded logical qubits. For example, the $[[625,25,6]]$ code reaches distance $9$ in $3.7$ seconds, while the $[[1600,64,6]]$ and $[[2500,100,10]]$ codes reach distances $12$ and $14$ in $34$ and $59$ seconds, respectively.

The search also reduces the number of weight-$d$ codewords when the code distance remains unchanged. For the $[[900,36,10]]$ code, the distance remains $d=10$, but the number of weight-$10$ codewords decreases from $A_{10}=20$ to $A_{10}=10$.

A representative optimization trajectory for the $[[625,25]]$ code begins at $(d,A_d)=(6,1)$ and passes through $(8,5)$ and $(8,2)$ before reaching $(9,10)$. A subsequent optimization round reduces $A_9$ from $10$ to $8$ without changing the distance. This illustrates how the search can improve the low-weight codeword distribution across multiple rounds, including rounds in which the distance remains unchanged.

\begin{figure*}
    \centering
    \includegraphics[width=\linewidth]{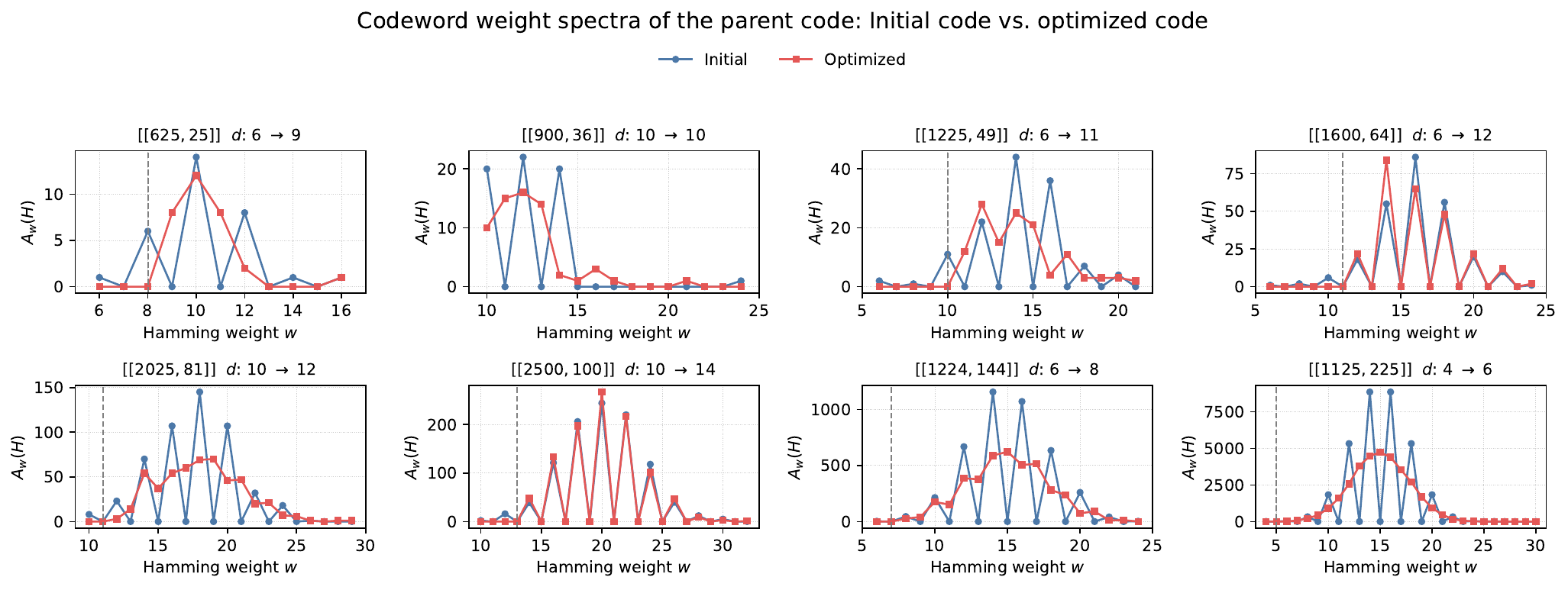}
    \caption{\textbf{Classical codeword weight distributions of the parent code: initial vs. optimized.} This figure presents the classical codeword weight distributions of the parent code for each $[[n,k]]$ code, comparing the initial design with the optimized one. The blue curve corresponds to the initial code, while the red curve represents the optimized code. The gray dashed line indicates the cutoff weight below which the optimized code contains no weight-$w$ codewords. In both cases, the classical parent code contains $2^{k_c}$ codewords. Overall, low-weight codewords present in the initial codes are reduced and effectively shifted toward higher-weight codewords.}
    \label{fig:hgp_weight_distributions}
\end{figure*}

Figure~\ref{fig:hgp_weight_distributions} compares the exact classical codeword weight distributions before and after optimization. The optimized codes generally contain fewer codewords at lower weights, with corresponding increases at higher weights. Because the parent rank is preserved, the total number of classical codewords remains unchanged.

\begin{table}
    \centering
    \small
    \renewcommand{\arraystretch}{1.2}
    \begin{tabular}{|c|c|c|c|c|}
        \hline
        Initial code &
      Optimized code &
        $A_{d_{\mathrm{init}}}^{\mathrm{init}}$ &
        $A_{d_{\mathrm{opt}}}^{\mathrm{opt}}$ &
        Runtime \\
        \hline \hline

        $[[625,25,6]]$
        & $[[625,25,9]]$
        & 1 & 8
        & 3.7s \\
        \hline
        $[[900,36,10]]$
        & $[[900,36,10]]$
        & 20 & 10
        & 9s \\
        \hline
        $[[1225,49,6]]$
        & $[[1225,49,11]]$
        & 2 & 12
        & 33s \\
        \hline
        $[[1600,64,6]]$
        & $[[1600,64,12]]$
        & 1 & 22
        & 34s \\
        \hline
        $[[2025,81,10]]$
        & $[[2025,81,12]]$
        & 8 & 3
        & 1m 18s \\
        \hline
        $[[2500,100,10]]$
        & $[[2500,100,14]]$
        & 2 & 48
        & 59s \\
        \hline
        $[[1224,144,6]]$
        & $[[1224,144,8]]$
        & 3 & 26
        & 3m 16s \\
        \hline
        $[[1125,225,4]]$
        & $[[1125,225,6]]$
        & 7 & 9
        & 1h 16m 42s \\
        \hline
    \end{tabular}
    \caption{
    Results of adversarial HGP code optimization. $A_w(H)$ denotes the number of nonzero classical codewords of Hamming weight $w$.}
    \label{tab:hgp_optimization_results}
\end{table}

\begin{table}
    \centering
    \small
    \setlength{\tabcolsep}{5pt}
    \renewcommand{\arraystretch}{1.2}
    \begin{tabular}{|c|c|c|c|c|c|}
        \hline
        $H$ & parent code & HGP code & $(d_v, d_c)$ & $k/n$ \\
        \hline \hline
        $15 \times 20$ & [20,5,6] & [[625,25,6]] & (3,4) & 4\% \\
        \hline
        $18 \times 24$ & [24,6,10] & [[900,36,10]] & (3,4) & 4\% \\
        \hline
        $21 \times 28$ & [28,7,6] & [[1225,49,6]] & (3,4) & 4\% \\
        \hline
        $24 \times 32$ & [32,8,6] & [[1600,64,6]] & (3,4) & 4\% \\
        \hline
        $27 \times 36$ & [36,9,10] & [[2025,81,10]] & (3,4) & 4\% \\
        \hline
        $30 \times 40$ & [40,10,10] & [[2500,100,10]] & (3,4) & 4\%  \\
        \hline
        $18 \times 30$ & [30,12,6] & [[1224,144,6]] & (3,5) & 11.8\% \\
        \hline
        $15 \times 30$ & [30,15,4] & [[1125,225,4]] & (3,6) & 20\% \\
        \hline
    \end{tabular}
    \caption{\textbf{Initial codes.} Here, $d_v$ and $d_c$ denote the variable degree and check degree.}
    \label{tab:initial_codes}
\end{table}

\begin{figure*}
    \centering
    \includegraphics[width=\linewidth]{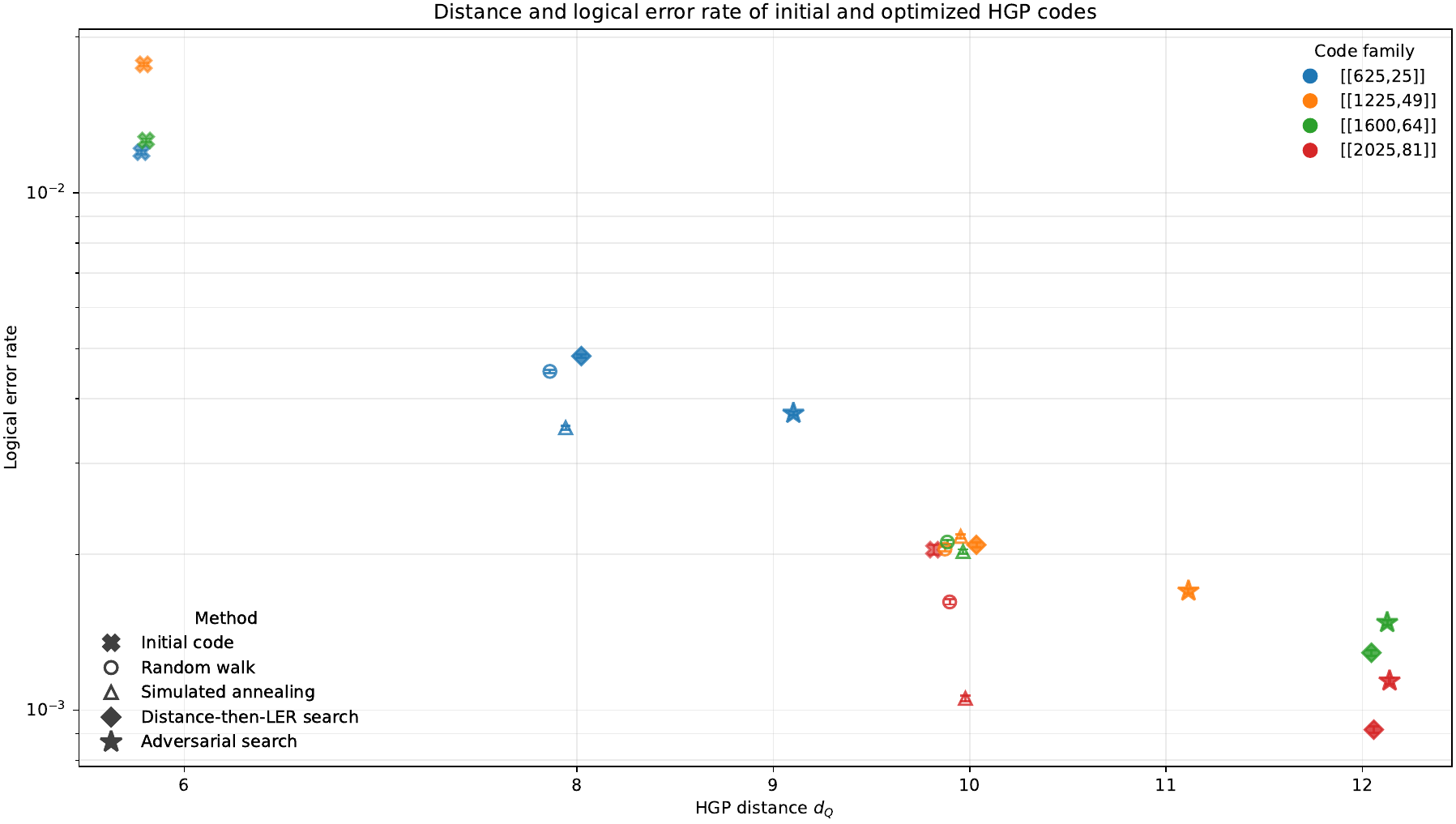}
    \caption{\textbf{Comparison of HGP code-optimization methods: logical error rate vs. quantum code distance $d$ for initial and optimized HGP codes.} We compare the unoptimized initial codes, the random walk and simulated annealing methods from previous work~\cite{freire2025optimizinghypergraphproductcodes}, and two methods from this work: distance preprocessing followed by LER-guided beam search as a decoder-in-the-loop baseline and the proposed adversarial search. The initial codes are evaluated using $10^6$ Monte Carlo trials, while all optimized codes are independently evaluated using $5\times10^6$ trials. Vertical error bars show the Monte Carlo standard errors of the LER estimates. Small horizontal offsets are applied only to separate overlapping markers; all distances take integer values.}
    \label{fig:main_algorithm_comparison}
\end{figure*}

\begin{table}[t]
\centering
\footnotesize
\setlength{\tabcolsep}{5pt}
\renewcommand{\arraystretch}{1.2}
\begin{tabular}{@{}lcr@{}}
\toprule
Method & $d$ & LER $\pm$ SE $(\times10^{-3})$ \\
\midrule

\multicolumn{3}{@{}l}{$[[625,25]]$} \\
Initial code & 6 & $11.9860 \pm 0.1088$ \\
Random walk & 8 & $4.5166 \pm 0.0300$ \\
Simulated annealing & 8 & $3.5142 \pm 0.0265$ \\
Distance-then-LER search & 8 & $4.8354 \pm 0.0310$ \\
Adversarial search & 9 & $3.7488 \pm 0.0273$ \\

\midrule
\multicolumn{3}{@{}l}{$[[1225,49]]$} \\
Initial code & 6 & $17.7190 \pm 0.1319$ \\
Random walk & 10 & $2.0482 \pm 0.0202$ \\
Simulated annealing & 10 & $2.1668 \pm 0.0208$ \\
Distance-then-LER search & 10 & $2.0868 \pm 0.0204$ \\
Adversarial search & 11 & $1.6992 \pm 0.0184$ \\

\midrule
\multicolumn{3}{@{}l}{$[[1600,64]]$} \\
Initial code & 6 & $12.6250 \pm 0.1116$ \\
Random walk & 10 & $2.1126 \pm 0.0205$ \\
Simulated annealing & 10 & $2.0254 \pm 0.0201$ \\
Distance-then-LER search & 12 & $1.2906 \pm 0.0161$ \\
Adversarial search & 12 & $1.4770 \pm 0.0172$ \\

\midrule
\multicolumn{3}{@{}l}{$[[2025,81]]$} \\
Initial code & 10 & $2.0420 \pm 0.0451$ \\
Random walk & 10 & $1.6184 \pm 0.0180$ \\
Simulated annealing & 10 & $1.0534 \pm 0.0145$ \\
Distance-then-LER search & 12 & $0.9166 \pm 0.0135$ \\
Adversarial search & 12 & $1.1386 \pm 0.0151$ \\

\bottomrule
\end{tabular}
\caption{
Distance and logical error rate (LER) of
initial and optimized HGP codes under
independent bit-flip noise at $p=0.03$,
decoded with BP+OSD.
LERs and Monte Carlo standard errors (SE)
are reported in units of $10^{-3}$.
Initial codes were evaluated using $10^6$
trials, while all optimized codes were
evaluated using $5\times10^6$ trials.
}
\label{tab:hgp-algorithm-comparison}
\end{table}

\subsubsection{Comparison of Optimization Methods}

We compare the proposed adversarial search with random walk, simulated annealing, and distance preprocessing followed by LER-guided search. The first two methods are based on Ref.~\cite{freire2025optimizinghypergraphproductcodes}, while the third provides a decoder-in-the-loop baseline.

Table~\ref{tab:hgp-algorithm-comparison} reports the quantum distances and logical error rates under independent bit-flip noise at $p=0.03$, using BP+OSD decoding. The decoder configuration is provided in Appendix~\ref{sec:hgp_score_validation}. The LER estimates and their Monte Carlo standard errors are reported for each method. Figure~\ref{fig:main_algorithm_comparison} illustrates the relationship between distance and LER across the compared methods.

For all four benchmarks, the adversarial search achieves larger distances than the random walk and simulated annealing baselines. For the $[[625,25]]$ benchmark, our method reaches $d=9$ in $3.7$ seconds, whereas the random walk and simulated annealing baselines reach $d=8$ after approximately $40$-$49$ hours in the reported runs. The random walk and simulated annealing baselines were optimized for the quantum erasure channel in Ref.~\cite{freire2025optimizinghypergraphproductcodes}, whereas their resulting codes are evaluated here under the same bit-flip noise model and BP+OSD decoder used for the other methods.

All four adversarially optimized codes also achieve lower LERs than their corresponding initial codes. However, a larger distance does not necessarily imply a lower LER under a particular decoder. For example, the adversarially optimized $[[1600,64,12]]$ code has an LER of $(1.4770\pm0.0172)\times10^{-3}$, compared with $(1.2906\pm0.0161)\times10^{-3}$ for the LER-guided baseline at the same distance.

The adversarial search uses the truncated classical codeword weight enumerator rather than repeated BP+OSD Monte Carlo simulations to evaluate candidates during optimization. This reduces the computational cost of candidate evaluation, allowing the search to explore more code modifications without repeated decoding simulations. However, minimizing the weight enumerator score does not guarantee the lowest decoder-specific LER. The relationship between the score and LER is further examined in Appendix~\ref{sec:hgp_score_validation}.

\subsection{BB Code Discovery and Optimization}
\label{sec:bb_numerical_results}

We apply the BB-code discovery procedure to weight-$6$ and weight-$8$ codes over a range of lattice dimensions, considering block lengths $50\leq n\leq800$ and $15\leq n\leq300$, respectively. We first identify initial codes by randomly sampling polynomials and keeping the resulting codes that satisfy the dimension and connectivity constraints. We then apply the adversarial framework to selected candidates using the procedure described in Sec.~\ref{sec:applying_to_BB}.

Tables~\ref{tab:bb_promising_candidates}, \ref{tab:bb_promising_candidates_w8}, and~\ref{tab:bb_promising_candidates_w8_b} list selected weight-$6$ and weight-$8$ BB codes, together with their defining polynomials, encoding rates, and distance estimates. For context and comparison, Symons \textit{et al.}~\cite{symons2026sequencesbivariatebicyclecodes} reported weight-$8$ BB codes, including $[[64,14,8]]$ and $[[144,14,14]]$, while Lu \textit{et al.}~\cite{lu2026quantumbivariatebicyclecodes} reported a $[[72,14,8]]$ code. Extensions beyond standard BB constructions have also yielded promising codes, including a weight-$8$ $[[144,16,12]]$ code over a non-Abelian group algebra~\cite{liu2026bivariatebicyclecodesgroup}. For weight-$6$ codes, Liang \textit{et al.}~\cite{Liang_2025} reported generalized toric codes on twisted tori, including a $[[340,16,18]]$ code.

For selected BB codes, we certify the exact code distance by solving mixed-integer linear programming (MILP) problems in both the $X$ and $Z$ logical sectors, using an integer-programming formulation adapted from Ref.~\cite{landahl2011faulttolerantquantumcomputingcolor}.

Distances are reported as exact when certified in this work or established in previous work. Otherwise, distances are reported as upper bounds obtained from logical operators identified using BP+OSD, due to the high computational cost of determining the exact quantum code distance. In such cases, the reported distance is denoted using $\leq$. Thus, $kd/n$ and $kd^2/n$ for the uncertified candidates are likewise upper bounds. We independently reevaluate the reported BB candidates using BP+OSD with a time-based stopping criterion, as detailed in Appendix~\ref{app:bb_bposd_details}.

To evaluate the performance of the adversarial framework, we compare the initial and optimized codes across the $414$ trajectories of the initial weight-$6$ search ($50\leq n\leq400$), using the observed distances and sampled scores recorded during each run. The minimum identified logical weight increases in $256$ trajectories ($61.8\%$); another $81$ ($19.6\%$) retain the same observed distance but reduce the sampled weight enumerator score. The remaining $77$ ($18.6\%$) show no improvement. The number of logical qubits $k$ increases in $12$ trajectories and does not decrease in this search. These improvements are measured using sampled logical-operator information and therefore do not necessarily imply corresponding improvements in the exact distance or complete logical operator weight distribution.

Table~\ref{tab:bb_optimization_gain} compares representative initial and optimized BB codes. For example, the observed distance of a $[[360,12]]$ code increases from $12$ to $24$ after two monomial replacements. These observed distances provide upper bounds on the true code distances.

We also evaluate the logical error rates of four representative initial codes and their corresponding optimized codes by the adversarial framework, as reported in Table~\ref{tab:bb-ler-comparison}. The evaluation is performed under bit-flip noise at $p=0.03$, using the same BP+OSD decoder configuration as in the HGP experiments.

All four optimized codes achieve lower LERs than their corresponding initial codes, with reductions ranging from approximately a factor of five to three orders of magnitude. These results further demonstrate that the adversarial framework can improve the logical error rate without directly using LER as a cost function during optimization.

\begin{table}[t]
\centering
\small
\renewcommand{\arraystretch}{1.2}
\begin{tabular}{lccc}
\hline
$[[n,k]]$ &
$d_{\mathrm{BP}}^{\mathrm{init}}
\to d_{\mathrm{BP}}^{\mathrm{opt}}$ &
Moves & Time (s) \\
\hline
$[[144,12]]$ & $8\to12$ & 1 & 4 \\
$[[288,12]]$ & $16\to18$ & 1 & 37 \\
$[[340,16]]$ & $14\to18$ & 1 & 26 \\
$[[360,12]]$ & $12\to24$ & 2 & 81 \\
$[[372,14]]$ & $8\to20$ & 13 & 85 \\
\hline
$[[294,22]]$ & $10\to10$ & 0 & --- \\
\hline
\end{tabular}

\caption{Representative BB code optimization results. The initial codes are obtained through random polynomial sampling and optimized using the adversarial framework. For comparison, each initial--optimized pair is evaluated using $2048$ BP+OSD probes per logical sector with the same random seed. The reported distances are observed upper bounds unless independently certified. Moves denotes the number of accepted monomial replacements, and Time is the optimization runtime in seconds, excluding initial random sampling. The optimized candidates also underwent independent distance reevaluation, as described in Appendix~\ref{app:bb_bposd_details}.}
\label{tab:bb_optimization_gain}
\end{table}

\begin{table}[h]
\centering
\footnotesize
\setlength{\tabcolsep}{4pt}
\renewcommand{\arraystretch}{1.2}
\begin{tabular}{@{}lcr@{}}
\toprule
Method & $d$ & LER $\pm$ SE $(\times10^{-3})$ \\
\midrule
\multicolumn{3}{@{}l}{$[[144,12]]$} \\
Initial code & $8$ & $16.4654 \pm 0.0569$ \\
Adversarial search & $12$ & $3.1172 \pm 0.0249$ \\
\midrule
\multicolumn{3}{@{}l}{$[[340,16]]$} \\
Initial code & $14$ & $0.3110 \pm 0.0079$ \\
Adversarial search & $\leq 18$ & $0.0154 \pm 0.0018$ \\
\midrule
\multicolumn{3}{@{}l}{$[[360,12]]$} \\
Initial code & $12$ & $0.3190 \pm 0.0080$ \\
Adversarial search & $\leq 24$ & $0.0050 \pm 0.0010$ \\
\midrule
\multicolumn{3}{@{}l}{$[[372,14]]$} \\
Initial code & $8$ & $3.7094 \pm 0.0272$ \\
Adversarial search & $\leq 20$ & $0.0036 \pm 0.0008$ \\
\bottomrule
\end{tabular}
\caption{Distance and logical error rate (LER) of initial and adversarially optimized BB codes under independent bit-flip noise at $p=0.03$, using the BP+OSD decoder configuration described in Appendix~\ref{sec:hgp_score_validation}. The initial and optimized codes correspond to those in Table~\ref{tab:bb_optimization_gain}. Distances marked with $\leq$ are upper bounds obtained using BP+OSD; otherwise, the distance is exact. LERs and Monte Carlo standard errors (SE) are reported in units of $10^{-3}$. Each code was evaluated using $5\times10^6$ trials.}
\label{tab:bb-ler-comparison}
\end{table}

\begin{table*}[tp]
\centering
\begin{tabular}{|c|c|c|c||c|c|c|}
\hline
Code & $(\ell,m)$ & $A$ & $B$ & $k/n$ & $kd/n$ & $kd^2/n$ \\
\hline\hline
$[[112,12,8]]$ & $(4,14)$ & $1+y+xy^{3}$ & $1+y^{4}+x^{2}y^{12}$
    & $\boldsymbol{10.71\%}$ & $0.857$ & $6.86$ \\
$[[126,12,\leq 10]]$ & $(7,9)$ & $1+y+xy^{5}$ & $1+x^{2}y^{2}+x^{4}y^{8}$
    & $\boldsymbol{9.52\%}$ & $\leq 0.952$ & $\leq 9.52$ \\
$[[144,12,12]]^{\dagger}$ & $(6,12)$ & $1+y+x^{3}y^{2}$ & $1+x+x^{2}y^{3}$
    & $8.33\%$ & $1.000$ & $12.00$ \\
$[[150,16, 8]]$ & $(5,15)$ & $1+y+y^{4}$ & $1+x+x^{3}y^{5}$
    & $\boldsymbol{10.67\%}$ & $0.853$ & $6.83$ \\
$[[170,16,\leq 10]]$ & $(5,17)$ & $1+y+xy^{9}$ & $1+y^{4}+x^{4}y^{2}$
    & $\boldsymbol{9.41\%}$ & $\leq 0.941$ & $\leq 9.41$ \\
$[[210,14,\leq 12]]$ & $(3,35)$ & $1+y+xy^{3}$ & $1+y^{11}+xy^{33}$
    & $6.67\%$ & $\leq 0.800$ & $\leq 9.60$ \\
$[[240,16,\leq 12]]$ & $(4,30)$ & $1+y+xy^{4}$ & $1+y^{14}+x^{2}y^{18}$
    & $6.67\%$ & $\leq 0.800$ & $\leq 9.60$ \\
$[[252,12,\leq 16]]$ & $(7,18)$ & $1+y+xy^{5}$ & $1+xy^{3}+x^{6}y^{8}$
    & $4.76\%$ & $\leq 0.762$ & $\boldsymbol{\leq 12.19}$ \\
$[[288,12,\leq 18]]^{\dagger}$ & $(4,36)$ & $1+y+xy^{2}$ & $1+y^{5}+x^{3}y^{25}$
    & $4.17\%$ & $\leq 0.750$ & $\boldsymbol{\leq 13.50}$ \\
$[[294,22,\leq 10]]$ & $(7,21)$ & $1+y+y^{5}$ & $1+xy+x^{5}y^{5}$
    & $7.48\%$ & $\leq 0.748$ & $\leq 7.48$ \\
$[[300,16,\leq 14]]$ & $(5,30)$ & $1+y+y^{4}$ & $1+x+x^{3}y^{5}$
    & $5.33\%$ & $\leq 0.747$ & $\leq 10.45$ \\
$[[336,14,\leq 18]]$ & $(4,42)$ & $1+y+xy^{5}$ & $1+xy^{2}+x^{3}y^{31}$
    & $4.17\%$ & $\leq 0.750$ & $\boldsymbol{\leq 13.50}$ \\
$[[336,20,\leq 12]]$ & $(4,42)$ & $1+y+xy^{5}$ & $1+y^{20}+x^{2}y^{4}$
    & $5.95\%$ & $\leq 0.714$ & $\leq 8.57$ \\
$[[340,16,\leq 18]]^{\ddagger}$ & $(5,34)$ & $1+y+xy^{9}$ & $1+y^{4}+x^{4}y^{19}$
    & $4.71\%$ & $\leq 0.847$ & $\boldsymbol{\leq 15.25}$ \\
$[[360,12,\leq 24]]^{\dagger}$ & $(6,30)$ & $1+y+x^{3}y^{5}$ & $1+x+x^{2}y^{9}$
    & $3.33\%$ & $\leq 0.800$ & $\boldsymbol{\leq 19.20}$ \\
$[[360,24,\leq 12]]$ & $(6,30)$ & $1+y+xy^{2}$ & $1+y^{8}+x^{2}y^{16}$
    & $6.67\%$ & $\leq 0.800$ & $\leq 9.60$ \\
$[[372,14,\leq 20]]$ & $(6,31)$ & $1+xy+x^{2}y^{12}$ & $1+x^{2}y^{8}+x^{4}y^{3}$
    & $3.76\%$ & $\leq 0.753$ & $\boldsymbol{\leq 15.05}$ \\
$[[392,18,\leq 16]]$ & $(7,28)$ & $1+y+y^{5}$ & $1+x+x^{3}y^{21}$
    & $4.59\%$ & $\leq 0.735$ & $\leq 11.76$ \\
$[[450,12,\leq 26]]$ & $(15,15)$ & $1+y+x$ & $1+xy^{5}+x^{9}y^{14}$
    & $2.67\%$ & $\leq 0.693$ & $\boldsymbol{\leq 18.03}$ \\
$[[450,16,\leq 22]]$ & $(15,15)$ & $1+y+x$ & $1+xy+x^{4}y^{9}$
    & $3.56\%$ & $\leq 0.782$ & $\boldsymbol{\leq 17.21}$ \\
$[[490,18,\leq 20]]$ & $(7,35)$ & $1+y+y^{5}$ & $1+x+x^{3}y^{7}$
    & $3.67\%$ & $\leq 0.735$ & $\boldsymbol{\leq 14.69}$ \\
$[[496,20,\leq 18]]$ & $(4,62)$ & $1+y+xy^{12}$ & $1+y^{6}+x^{2}y^{16}$
    & $4.03\%$ & $\leq 0.726$ & $\boldsymbol{\leq 13.06}$ \\
$[[504,12,\leq 24]]$ & $(7,36)$ & $1+y+xy^{14}$ & $1+x^{2}y^{16}+x^{4}y^{10}$
    & $2.38\%$ & $\leq 0.571$ & $\boldsymbol{\leq 13.71}$ \\
$[[504,14,\leq 24]]$ & $(3,84)$ & $1+y+y^{26}$ & $1+xy+x^{2}y^{47}$
    & $2.78\%$ & $\leq 0.667$ & $\boldsymbol{\leq 16.00}$ \\
$[[504,16,\leq 18]]$ & $(6,42)$ & $1+y+xy^{3}$ & $1+y^{13}+x^{5}y^{16}$
    & $3.17\%$ & $\leq 0.571$ & $\leq 10.29$ \\
$[[504,20,\leq 18]]$ & $(14,18)$ & $1+xy+x^{3}y^{2}$ & $1+x^{2}y^{4}+x^{6}y^{14}$
    & $3.97\%$ & $\leq 0.714$ & $\boldsymbol{\leq 12.86}$ \\
$[[504,24,\leq 16]]$ & $(14,18)$ & $1+y+xy^{5}$ & $1+x^{2}y^{2}+x^{4}y^{8}$
    & $4.76\%$ & $\leq 0.762$ & $\boldsymbol{\leq 12.19}$ \\
$[[510,16,\leq 24]]$ & $(5,51)$ & $1+y+xy^{3}$ & $1+xy^{8}+x^{4}y^{27}$
    & $3.14\%$ & $\leq 0.753$ & $\boldsymbol{\leq 18.07}$ \\
$[[540,12,\leq 24]]$ & $(9,30)$ & $1+xy+x^{2}y^{3}$ & $1+xy^{9}+x^{2}y^{23}$
    & $2.22\%$ & $\leq 0.533$ & $\boldsymbol{\leq 12.80}$ \\
$[[558,14,\leq 28]]$ & $(9,31)$ & $1+xy+x^{2}y^{12}$ & $1+x^{2}y^{9}+x^{7}y^{7}$
    & $2.51\%$ & $\leq 0.703$ & $\boldsymbol{\leq 19.67}$ \\
$[[630,12,\leq 30]]$ & $(5,63)$ & $1+y+xy^{8}$ & $1+y^{6}+x^{2}y^{43}$
    & $1.90\%$ & $\leq 0.571$ & $\boldsymbol{\leq 17.14}$ \\
$[[630,14,\leq 28]]$ & $(3,105)$ & $1+y+xy^{3}$ & $1+y^{23}+x^{2}y^{34}$
    & $2.22\%$ & $\leq 0.622$ & $\boldsymbol{\leq 17.42}$ \\
$[[630,18,\leq 26]]$ & $(15,21)$ & $1+xy+x^{2}y^{3}$ & $1+xy^{9}+x^{8}y^{20}$
    & $2.86\%$ & $\leq 0.743$ & $\boldsymbol{\leq 19.31}$ \\
$[[630,20,\leq 24]]$ & $(5,63)$ & $1+y+y^{8}$ & $1+xy^{3}+x^{3}y^{53}$
    & $3.17\%$ & $\leq 0.762$ & $\boldsymbol{\leq 18.29}$ \\
$[[648,12,\leq 34]]$ & $(6,54)$ & $1+y+x^{3}y^{5}$ & $1+xy^{2}+x^{5}y^{13}$
    & $1.85\%$ & $\leq 0.630$ & $\boldsymbol{\leq 21.41}$ \\
$[[672,14,\leq 28]]$ & $(6,56)$ & $1+xy+x^{2}y^{3}$ & $1+xy^{11}+x^{2}y^{47}$
    & $2.08\%$ & $\leq 0.583$ & $\boldsymbol{\leq 16.33}$ \\
$[[672,16,\leq 26]]$ & $(14,24)$ & $1+xy+x^{3}y^{8}$ & $1+xy^{23}+x^{3}y^{4}$
    & $2.38\%$ & $\leq 0.619$ & $\boldsymbol{\leq 16.10}$ \\
$[[672,28,\leq 18]]$ & $(12,28)$ & $1+xy+x^{2}y^{3}$ & $1+x^{2}y^{6}+x^{4}y^{2}$
    & $4.17\%$ & $\leq 0.750$ & $\boldsymbol{\leq 13.50}$ \\
$[[720,12,\leq 34]]$ & $(3,120)$ & $1+y+xy^{4}$ & $1+y^{22}+x^{2}y^{99}$
    & $1.67\%$ & $\leq 0.567$ & $\boldsymbol{\leq 19.27}$ \\
$[[720,24,\leq 20]]$ & $(6,60)$ & $1+y+xy^{2}$ & $1+y^{8}+x^{2}y^{16}$
    & $3.33\%$ & $\leq 0.667$ & $\boldsymbol{\leq 13.33}$ \\
$[[744,14,\leq 26]]$ & $(3,124)$ & $1+xy+x^{2}y^{18}$ & $1+xy^{30}+x^{2}y^{17}$
    & $1.88\%$ & $\leq 0.489$ & $\boldsymbol{\leq 12.72}$ \\
$[[744,18,\leq 30]]$ & $(6,62)$ & $1+xy+x^{2}y^{13}$ & $1+xy^{11}+x^{2}y^{39}$
    & $2.42\%$ & $\leq 0.726$ & $\boldsymbol{\leq 21.77}$ \\
$[[744,20,\leq 24]]$ & $(6,62)$ & $1+y^{2}+x^{2}y^{28}$ & $1+xy^{19}+x^{2}y^{39}$
    & $2.69\%$ & $\leq 0.645$ & $\boldsymbol{\leq 15.48}$ \\
$[[756,12,\leq 38]]$ & $(7,54)$ & $1+y+xy^{5}$ & $1+xy^{29}+x^{4}y^{32}$
    & $1.59\%$ & $\leq 0.603$ & $\boldsymbol{\leq 22.92}$ \\
$[[756,16,\leq 34]]$ & $(6,63)$ & $1+y+x^{3}y^{8}$ & $1+xy^{10}+x^{3}y^{13}$
    & $2.12\%$ & $\leq 0.720$ & $\boldsymbol{\leq 24.47}$ \\
$[[756,20,\leq 24]]$ & $(18,21)$ & $1+x+x^{5}y^{3}$ & $1+xy^{5}+x^{11}y^{7}$
    & $2.65\%$ & $\leq 0.635$ & $\boldsymbol{\leq 15.24}$ \\
$[[762,14,\leq 34]]$ & $(3,127)$ & $1+y+xy^{7}$ & $1+y^{45}+x^{2}y^{68}$
    & $1.84\%$ & $\leq 0.625$ & $\boldsymbol{\leq 21.24}$ \\
$[[762,18,\leq 32]]$ & $(3,127)$ & $1+xy+x^{2}y^{7}$ & $1+xy^{13}+x^{2}y^{55}$
    & $2.36\%$ & $\leq 0.756$ & $\boldsymbol{\leq 24.19}$ \\
$[[768,12,\leq 36]]$ & $(4,96)$ & $1+y+xy^{8}$ & $1+y^{41}+x^{3}y^{43}$
    & $1.56\%$ & $\leq 0.562$ & $\boldsymbol{\leq 20.25}$ \\
$[[768,24,\leq 22]]$ & $(8,48)$ & $1+y+xy^{2}$ & $1+x^{2}y^{14}+x^{4}y^{34}$
    & $3.12\%$ & $\leq 0.688$ & $\boldsymbol{\leq 15.12}$ \\
$[[784,24,\leq 24]]$ & $(14,28)$ & $1+y+x^{7}y^{3}$ & $1+x^{2}+x^{8}y^{10}$
    & $3.06\%$ & $\leq 0.735$ & $\boldsymbol{\leq 17.63}$ \\
\hline
\end{tabular}
\caption{Selected promising weight-6 bivariate-bicycle (BB) codes with $50\le n\le 800$, compared with the $[[144,12,12]]$ Gross code. Bold entries are numerically above the corresponding Gross-code values ($k/n=8.33\%$, $kd/n=1.000$, $kd^2/n=12.00$). Distances without ``$\leq$'' are exact. Otherwise, distances and the corresponding distance-dependent metrics are upper bounds obtained from BP+OSD reevaluation, as described in Appendix~\ref{app:bb_bposd_details}, and therefore do not necessarily establish improvements over the Gross code. $^{\dagger}$Parameters coincide with BB codes reported by Bravyi \emph{et al.}~\cite{bbcode}. The $[[112,12,8]]$ code is permutation-equivalent to a code listed in the QEC Challenge database~\cite{qecchallenge112128}. $^{\ddagger}$ A code with parameters $[[340,16,18]]$ has previously been reported by Liang \textit{et al.}~\cite{Liang_2025}.}
\label{tab:bb_promising_candidates}
\end{table*}

\begin{table*}[tp]
\centering
\footnotesize
\setlength{\tabcolsep}{4pt}
\renewcommand{\arraystretch}{1.05}
\begin{tabular}{|c|c|c|c||c|c|c|}
\hline
Code & $(\ell,m)$ & $A$ & $B$ & $k/n$ & $kd/n$ & $kd^2/n$ \\
\hline\hline
$[[42,6,7]]$ & $(3,7)$ & $1+y+x+xy^{3}$ & $1+y+x^{2}y^{2}+x^{2}y^{4}$
    & $14.29\%$ & $1.000$ & $7.00$ \\
$[[42,8,6]]$ & $(3,7)$ & $1+y+y^{2}+xy^{4}$ & $1+y^{3}+xy^{5}+x^{2}y^{4}$
    & $19.05\%$ & $1.143$ & $6.86$ \\
$[[56,14,\leq 6]]$ & $(4,7)$ & $1+y+xy^{2}+xy^{4}$ & $1+y+x^{3}y^{3}+x^{3}y^{6}$
    & $25.00\%$ & $\leq 1.500$ & $\leq 9.00$ \\
$[[60,12,7]]$ & $(3,10)$ & $1+y+y^{3}+xy^{8}$ & $1+y^{4}+xy^{9}+x^{2}y$
    & $20.00\%$ & $1.400$ & $9.80$ \\
$[[72,10,\leq 9]]$ & $(3,12)$ & $1+y+y^{3}+xy^{2}$ & $1+y+x^{2}+x^{2}y^{5}$
    & $13.89\%$ & $\leq 1.250$ & $\leq 11.25$ \\
$[[80,6,\leq 12]]$ & $(5,8)$ & $1+y+y^{2}+xy^{3}$ & $1+y^{3}+xy^{6}+x^{4}y$
    & $7.50\%$ & $\leq 0.900$ & $\leq 10.80$ \\
$[[84,12,\leq 10]]$ & $(3,14)$ & $1+y+xy^{2}+xy^{4}$ & $1+y^{3}+x^{2}y^{5}+x^{2}y^{11}$
    & $14.29\%$ & $\leq 1.429$ & $\leq 14.29$ \\
$[[84,18,7]]$ & $(6,7)$ & $1+y+xy^{2}+xy^{4}$ & $1+y+x^{2}y^{3}+x^{2}y^{6}$
    & $21.43\%$ & $1.500$ & $10.50$ \\
$[[90,10,\leq 11]]$ & $(3,15)$ & $1+y+y^{4}+x$ & $1+y+xy^{2}+x^{2}y^{5}$
    & $11.11\%$ & $\leq 1.222$ & $\leq 13.44$ \\
$[[90,14,\leq 9]]$ & $(3,15)$ & $1+y+y^{4}+x$ & $1+y+xy^{4}+x^{2}y^{6}$
    & $15.56\%$ & $\leq 1.400$ & $\leq 12.60$ \\
$[[96,10,\leq 12]]$ & $(4,12)$ & $1+y+x+xy^{3}$ & $1+y^{5}+xy^{6}+x^{3}y^{7}$
    & $10.42\%$ & $\leq 1.250$ & $\leq 15.00$ \\
$[[96,18,\leq 8]]$ & $(4,12)$ & $1+y+y^{3}+xy$ & $1+y^{4}+xy^{10}+x^{2}y^{9}$
    & $18.75\%$ & $\leq 1.500$ & $\leq 12.00$ \\
$[[98,20,7]]$ & $(7,7)$ & $1+y+x+xy$ & $1+y^{2}+x^{2}y+x^{2}y^{4}$
    & $20.41\%$ & $1.429$ & $10.00$ \\
$[[112,12,\leq 12]]$ & $(4,14)$ & $1+y+xy^{2}+x^{3}y^{5}$ & $1+y^{2}+xy^{12}+x^{3}y^{8}$
    & $10.71\%$ & $\leq 1.286$ & $\leq 15.43$ \\
$[[112,18,\leq 10]]$ & $(4,14)$ & $1+y+xy^{2}+xy^{5}$ & $1+y^{5}+xy^{3}+x^{3}y^{13}$
    & $16.07\%$ & $\leq 1.607$ & $\leq 16.07$ \\
$[[112,22,7]]$ & $(4,14)$ & $1+y^{2}+xy+xy^{5}$ & $1+y^{2}+xy^{4}+xy^{10}$
    & $19.64\%$ & $1.375$ & $9.62$ \\
$[[120,10,\leq 14]]$ & $(6,10)$ & $1+y+x+x^{4}y^{4}$ & $1+xy^{2}+x^{3}y^{8}+x^{4}y^{5}$
    & $8.33\%$ & $\leq 1.167$ & $\leq 16.33$ \\
$[[120,12,\leq 13]]$ & $(3,20)$ & $1+y+xy^{4}+x^{2}y^{11}$ & $1+y^{4}+xy+x^{2}y^{9}$
    & $10.00\%$ & $\leq 1.300$ & $\leq 16.90$ \\
$[[120,20,\leq 10]]$ & $(6,10)$ & $1+y+x+x^{3}y^{9}$ & $1+y^{3}+x^{4}+x^{5}y^{6}$
    & $16.67\%$ & $\leq 1.667$ & $\leq 16.67$ \\
$[[126,12,\leq 14]]$ & $(3,21)$ & $1+y+y^{4}+xy^{6}$ & $1+y^{2}+xy^{12}+x^{2}y^{8}$
    & $9.52\%$ & $\leq 1.333$ & $\leq 18.67$ \\
$[[126,14,\leq 13]]$ & $(7,9)$ & $1+y+xy^{5}+x^{2}y^{5}$ & $1+xy^{3}+x^{2}y^{8}+x^{5}y^{6}$
    & $11.11\%$ & $\leq 1.444$ & $\leq 18.78$ \\
$[[126,18,\leq 12]]$ & $(3,21)$ & $1+y+y^{3}+xy$ & $1+y^{4}+xy^{7}+xy^{12}$
    & $14.29\%$ & $\leq 1.714$ & $\leq 20.57$ \\
$[[126,26,\leq 8]]$ & $(3,21)$ & $1+y+y^{3}+y^{8}$ & $1+y^{6}+xy^{2}+x^{2}y^{16}$
    & $20.63\%$ & $\leq 1.651$ & $\leq 13.21$ \\
$[[128,22,\leq 10]]$ & $(4,16)$ & $1+y+y^{3}+xy^{2}$ & $1+y^{5}+xy^{13}+x^{3}y^{12}$
    & $17.19\%$ & $\leq 1.719$ & $\leq 17.19$ \\
$[[128,28,\leq 8]]$ & $(4,16)$ & $1+y+x+xy^{9}$ & $1+y^{3}+xy^{3}+xy^{8}$
    & $21.88\%$ & $\leq 1.750$ & $\leq 14.00$ \\
$[[144,10,\leq 16]]$ & $(8,9)$ & $1+x+x^{4}y+x^{5}y^{2}$ & $1+x+x^{4}y^{5}+x^{5}y^{3}$
    & $6.94\%$ & $\leq 1.111$ & $\leq 17.78$ \\
$[[150,18,\leq 13]]$ & $(5,15)$ & $1+y+x+xy^{4}$ & $1+y^{2}+x^{2}y^{10}+x^{4}y^{6}$
    & $12.00\%$ & $\leq 1.560$ & $\leq 20.28$ \\
$[[160,12,\leq 16]]$ & $(4,20)$ & $1+y+x+xy^{13}$ & $1+y^{5}+xy^{3}+xy^{14}$
    & $7.50\%$ & $\leq 1.200$ & $\leq 19.20$ \\
$[[160,34,\leq 8]]$ & $(4,20)$ & $1+y+y^{5}+x^{2}y^{6}$ & $1+y^{5}+xy+x^{3}y^{16}$
    & $21.25\%$ & $\leq 1.700$ & $\leq 13.60$ \\
$[[168,16,\leq 16]]$ & $(3,28)$ & $1+y+xy^{5}+x^{2}y^{12}$ & $1+y^{4}+xy^{27}+x^{2}y^{13}$
    & $9.52\%$ & $\leq 1.524$ & $\leq 24.38$ \\
$[[168,20,\leq 14]]$ & $(3,28)$ & $1+y+xy^{5}+x^{2}y^{12}$ & $1+y^{4}+xy^{13}+x^{2}y^{13}$
    & $11.90\%$ & $\leq 1.667$ & $\leq 23.33$ \\
$[[170,18,\leq 15]]$ & $(5,17)$ & $1+y+x+x^{3}y^{8}$ & $1+y^{3}+x^{2}y^{4}+x^{2}y^{16}$
    & $10.59\%$ & $\leq 1.588$ & $\leq 23.82$ \\
$[[180,14,\leq 16]]$ & $(6,15)$ & $1+y+y^{6}+xy^{2}$ & $1+y^{2}+x^{2}y^{7}+x^{3}y^{9}$
    & $7.78\%$ & $\leq 1.244$ & $\leq 19.91$ \\
$[[186,16,\leq 16]]$ & $(3,31)$ & $1+y+xy^{2}+xy^{6}$ & $1+y^{6}+x^{2}y^{23}+x^{2}y^{30}$
    & $8.60\%$ & $\leq 1.376$ & $\leq 22.02$ \\
$[[192,20,\leq 16]]$ & $(8,12)$ & $1+y+x+x^{2}y^{4}$ & $1+y^{3}+x^{2}y^{11}+x^{3}y^{5}$
    & $10.42\%$ & $\leq 1.667$ & $\leq 26.67$ \\
$[[192,22,\leq 14]]$ & $(4,24)$ & $1+y+y^{10}+x^{2}y^{9}$ & $1+y^{3}+xy^{2}+x^{3}y^{5}$
    & $11.46\%$ & $\leq 1.604$ & $\leq 22.46$ \\
$[[192,26,\leq 12]]$ & $(4,24)$ & $1+y+y^{4}+x^{2}y^{9}$ & $1+y^{3}+xy^{2}+x^{3}y^{5}$
    & $13.54\%$ & $\leq 1.625$ & $\leq 19.50$ \\
$[[192,38,\leq 8]]$ & $(4,24)$ & $1+y+y^{6}+x^{2}y^{7}$ & $1+y^{6}+xy+x^{3}y^{7}$
    & $19.79\%$ & $\leq 1.583$ & $\leq 12.67$ \\
\hline
\end{tabular}
\caption{Selected weight-8 bivariate-bicycle (BB) codes with $15\leq n\leq 200$. Each of $A$ and $B$ contains four monomials, giving stabilizer weight 8. Distances without ``$\leq$'' are certified using MILP. Otherwise, the reported distances and corresponding distance-dependent metrics are upper bounds obtained from BP+OSD reevaluation, as detailed in Appendix~\ref{app:bb_bposd_details}.}
\label{tab:bb_promising_candidates_w8}
\end{table*}

\begin{table*}[tp]
\centering
\footnotesize
\setlength{\tabcolsep}{4pt}
\renewcommand{\arraystretch}{1.05}
\begin{tabular}{|c|c|c|c||c|c|c|}
\hline
Code & $(\ell,m)$ & $A$ & $B$ & $k/n$ & $kd/n$ & $kd^2/n$ \\
\hline\hline
$[[204,18,\leq 16]]$ & $(3,34)$ & $1+y^{2}+xy^{3}+x^{2}y^{28}$ & $1+y^{8}+xy^{12}+x^{2}y^{27}$
    & $8.82\%$ & $\leq 1.412$ & $\leq 22.59$ \\
$[[204,22,\leq 16]]$ & $(6,17)$ & $1+y+xy^{3}+x^{4}y^{15}$ & $1+y^{3}+x^{2}y^{8}+x^{5}y^{12}$
    & $10.78\%$ & $\leq 1.725$ & $\leq 27.61$ \\
$[[210,14,\leq 20]]$ & $(3,35)$ & $1+y+xy^{3}+x^{2}y^{17}$ & $1+y^{5}+xy^{25}+x^{2}y^{18}$
    & $6.67\%$ & $\leq 1.333$ & $\leq 26.67$ \\
$[[224,20,\leq 18]]$ & $(4,28)$ & $1+y+y^{4}+xy^{6}$ & $1+y^{9}+xy^{25}+x^{3}y^{24}$
    & $8.93\%$ & $\leq 1.607$ & $\leq 28.93$ \\
$[[224,24,\leq 16]]$ & $(4,28)$ & $1+y+y^{8}+x$ & $1+y+x^{3}y^{4}+x^{3}y^{23}$
    & $10.71\%$ & $\leq 1.714$ & $\leq 27.43$ \\
$[[224,34,\leq 10]]$ & $(4,28)$ & $1+y+xy^{2}+xy^{5}$ & $1+y^{8}+x^{2}y^{2}+x^{2}y^{12}$
    & $15.18\%$ & $\leq 1.518$ & $\leq 15.18$ \\
$[[240,16,\leq 17]]$ & $(5,24)$ & $1+y+xy^{4}+x^{2}y^{17}$ & $1+y^{4}+xy^{15}+x^{4}y^{3}$
    & $6.67\%$ & $\leq 1.133$ & $\leq 19.27$ \\
$[[240,18,\leq 20]]$ & $(6,20)$ & $1+y+xy^{2}+x^{4}y^{4}$ & $1+y^{3}+xy^{18}+x^{3}y^{6}$
    & $7.50\%$ & $\leq 1.500$ & $\leq 30.00$ \\
$[[240,42,\leq 8]]$ & $(4,30)$ & $1+y+x+x^{3}y^{16}$ & $1+y^{6}+xy^{21}+x^{3}$
    & $17.50\%$ & $\leq 1.400$ & $\leq 11.20$ \\
$[[248,14,\leq 20]]$ & $(4,31)$ & $1+y+xy^{8}+x^{3}y^{11}$ & $1+y^{5}+xy^{3}+x^{3}y^{27}$
    & $5.65\%$ & $\leq 1.129$ & $\leq 22.58$ \\
$[[248,16,\leq 20]]$ & $(4,31)$ & $1+y+xy^{5}+xy^{19}$ & $1+xy^{6}+x^{2}y^{23}+x^{3}y^{2}$
    & $6.45\%$ & $\leq 1.290$ & $\leq 25.81$ \\
$[[252,14,\leq 21]]$ & $(3,42)$ & $1+y+y^{8}+xy^{5}$ & $1+y^{4}+xy^{41}+x^{2}y^{18}$
    & $5.56\%$ & $\leq 1.167$ & $\leq 24.50$ \\
$[[252,16,\leq 21]]$ & $(9,14)$ & $1+y^{2}+x+x^{2}y^{6}$ & $1+xy^{10}+x^{3}y+x^{7}y^{7}$
    & $6.35\%$ & $\leq 1.333$ & $\leq 28.00$ \\
$[[252,18,\leq 20]]$ & $(7,18)$ & $1+y^{2}+xy^{5}+x^{3}y^{12}$ & $1+y^{6}+x^{2}y^{17}+x^{4}y^{5}$
    & $7.14\%$ & $\leq 1.429$ & $\leq 28.57$ \\
$[[252,20,\leq 19]]$ & $(9,14)$ & $1+y+xy^{4}+x^{7}y^{7}$ & $1+y^{2}+xy+x^{4}y^{3}$
    & $7.94\%$ & $\leq 1.508$ & $\leq 28.65$ \\
$[[256,20,\leq 20]]$ & $(4,32)$ & $1+y+y^{15}+xy^{2}$ & $1+xy^{13}+x^{2}y^{9}+x^{3}y^{8}$
    & $7.81\%$ & $\leq 1.562$ & $\leq 31.25$ \\
$[[256,22,\leq 18]]$ & $(8,16)$ & $1+y+x+x^{2}y^{3}$ & $1+xy+x^{2}y^{7}+x^{3}y^{14}$
    & $8.59\%$ & $\leq 1.547$ & $\leq 27.84$ \\
$[[256,48,\leq 8]]$ & $(4,32)$ & $1+y+y^{16}+xy$ & $1+y^{7}+x^{2}y^{23}+x^{3}$
    & $18.75\%$ & $\leq 1.500$ & $\leq 12.00$ \\
$[[270,14,\leq 23]]$ & $(3,45)$ & $1+y+y^{7}+xy^{11}$ & $1+y^{19}+xy^{18}+x^{2}y^{25}$
    & $5.19\%$ & $\leq 1.193$ & $\leq 27.43$ \\
$[[270,26,\leq 13]]$ & $(9,15)$ & $1+y+y^{3}+x^{3}y^{5}$ & $1+xy+x^{3}y^{7}+x^{4}y^{14}$
    & $9.63\%$ & $\leq 1.252$ & $\leq 16.27$ \\
$[[280,10,\leq 28]]$ & $(7,20)$ & $1+xy+x^{2}y^{5}+x^{4}y^{2}$ & $1+xy^{7}+x^{2}y^{6}+x^{4}y$
    & $3.57\%$ & $\leq 1.000$ & $\leq 28.00$ \\
$[[280,16,\leq 23]]$ & $(10,14)$ & $1+y+xy^{2}+x^{9}y^{5}$ & $1+xy^{6}+x^{3}y^{12}+x^{7}y^{3}$
    & $5.71\%$ & $\leq 1.314$ & $\leq 30.23$ \\
$[[288,18,\leq 22]]$ & $(4,36)$ & $1+y+y^{9}+xy^{4}$ & $1+y^{15}+xy^{14}+x^{2}y^{20}$
    & $6.25\%$ & $\leq 1.375$ & $\leq 30.25$ \\
$[[288,24,\leq 18]]$ & $(12,12)$ & $1+y+x+x^{2}y^{4}$ & $1+xy^{8}+x^{4}y^{2}+x^{8}y^{9}$
    & $8.33\%$ & $\leq 1.500$ & $\leq 27.00$ \\
$[[288,32,\leq 12]]$ & $(12,12)$ & $1+y+y^{4}+x^{3}$ & $1+y^{2}+x^{2}+x^{8}y^{8}$
    & $11.11\%$ & $\leq 1.333$ & $\leq 16.00$ \\
$[[288,36,\leq 12]]$ & $(12,12)$ & $1+y+y^{4}+x^{3}$ & $1+y^{2}+x^{2}y^{2}+x^{10}y^{6}$
    & $12.50\%$ & $\leq 1.500$ & $\leq 18.00$ \\
$[[294,12,\leq 25]]$ & $(3,49)$ & $1+y+xy^{4}+xy^{9}$ & $1+y^{12}+xy^{6}+xy^{23}$
    & $4.08\%$ & $\leq 1.020$ & $\leq 25.51$ \\
$[[294,14,\leq 25]]$ & $(3,49)$ & $1+y+xy^{3}+x^{2}y^{24}$ & $1+y^{12}+xy^{32}+x^{2}y^{32}$
    & $4.76\%$ & $\leq 1.190$ & $\leq 29.76$ \\
$[[294,26,\leq 16]]$ & $(7,21)$ & $1+y+y^{8}+x$ & $1+y^{3}+y^{6}+x^{5}y^{18}$
    & $8.84\%$ & $\leq 1.415$ & $\leq 22.64$ \\
$[[300,10,\leq 27]]$ & $(10,15)$ & $1+y+x+x^{3}y^{2}$ & $1+y^{2}+x^{4}y^{12}+x^{7}y^{10}$
    & $3.33\%$ & $\leq 0.900$ & $\leq 24.30$ \\
$[[300,14,\leq 20]]$ & $(10,15)$ & $1+y+x+x^{5}y^{13}$ & $1+y^{6}+x^{6}y^{13}+x^{9}y^{13}$
    & $4.67\%$ & $\leq 0.933$ & $\leq 18.67$ \\
$[[300,20,\leq 20]]$ & $(5,30)$ & $1+y+x+x^{2}y^{17}$ & $1+y^{2}+x^{2}y^{23}+x^{3}y^{5}$
    & $6.67\%$ & $\leq 1.333$ & $\leq 26.67$ \\
$[[300,26,\leq 18]]$ & $(10,15)$ & $1+y+x+x^{2}y^{11}$ & $1+xy^{7}+x^{4}y^{12}+x^{8}y^{10}$
    & $8.67\%$ & $\leq 1.560$ & $\leq 28.08$ \\
$[[300,28,\leq 18]]$ & $(10,15)$ & $1+y+x+x^{3}y^{11}$ & $1+y^{6}+xy+x^{9}y^{10}$
    & $9.33\%$ & $\leq 1.680$ & $\leq 30.24$ \\
$[[300,38,\leq 10]]$ & $(5,30)$ & $1+y+y^{3}+y^{7}$ & $1+y^{9}+xy^{2}+xy^{14}$
    & $12.67\%$ & $\leq 1.267$ & $\leq 12.67$ \\
\hline
\end{tabular}

\caption{Selected promising weight-8 BB codes with $201\le n\le 300$, continued from Table~\ref{tab:bb_promising_candidates_w8}. The notation and upper-bound conventions follow the preceding table. The certified lower bound is $d\ge 5$ for $251\le n\le 300$; no lower bound was recorded for $201\le n\le 250$.}
\label{tab:bb_promising_candidates_w8_b}
\end{table*}

\section{Conclusion}
\label{sec:conclusion}
We presented an adversarial game framework for code optimization involving two competing players: a code optimizer and an adversarial environment. In our particular implementation, minimum-weight undetectable errors identified by the adversarial environment guide code modifications, while a truncated weight enumerator-based cost function is used to evaluate the resulting candidate codes. 

For symmetric HGP codes, exact classical codeword information enables efficient Tanner-graph optimization. For BB codes, sampled logical-operator translation orbits provide corresponding guidance for polynomial modifications. The HGP optimization results demonstrate improvements in quantum distance and the truncated codeword weight enumerator without repeated Monte Carlo LER evaluation during optimization. For BB codes, the adversarial framework improves the observed distance in $61.8\%$ of optimization trajectories ($256$ of $414$), with another $19.6\%$ ($81$ of $414$) showing improvements in the sampled weight enumerator score at unchanged observed distance. For both code families, all evaluated adversarially optimized codes achieve lower LERs than their corresponding initial codes, despite not using LER as the optimization objective. The BB search also identifies candidate codes across a range of block lengths and encoding rates, although most distances remain uncertified. 

In addition to certifying the remaining BB-code distances and evaluating the performance of the discovered codes under circuit-level noise, future work includes exploring learning-based approaches to extend the proposed framework to incorporate hardware-dependent constraints and also the costs of fault-tolerant logical operations. The two roles in the proposed protocol, code optimizer and adversarial environment, could also be implemented using LLM-based agents, building on recent advances in automated qLDPC code discovery~\cite{liu2026largelanguagemodeldiscoveryquantumldpc,qian2026multiagentdiscoverypracticalquantum}.

\section*{AI Use Disclosure}
\label{sec:ai_use_disclosure}

OpenAI Codex was used to assist with the implementation of numerical experiments. Anthropic Claude Opus 5.5 was used to assist with the creation of illustrations used in the figures. OpenAI ChatGPT (GPT-6) was used to suggest improvements to wording and clarity in the manuscript, and to identify missing references. The authors directed and reviewed the AI-assisted work and are responsible for the accuracy of the implementations, figures, and reported scientific results.

\section{Acknowledgments}
This work was supported by the NSF CAREER Award No. CCF-2237356. D.Y. also acknowledges support from a QNMI graduate fellowship.

\bibliography{references}

\appendix
\section{Additional Details for HGP Code Optimization}

\label{app:hgp}

\subsection{Detection Counts and Computational Cost}
\label{app:hgp_actions}

We derive the detection counts for Tanner-graph modifications and explain how error-incidence vectors reduce their computational cost. Let $H\in\mathbb F_2^{m\times n}$ be the current full-row-rank parent matrix, and write $\mathcal E_{\min}(H)=\{x^{(1)},\ldots,x^{(T)}\}$ for its complete minimum-weight nonzero codeword set. For each variable node $v_i$, the incidence vector $\mathbf b_i\in\mathbb F_2^T$ is defined in
Eq.~\eqref{eq:hgp_error_incidence}.

\subsubsection{Detection Counts for Tanner-Graph Modifications}

For a clean swap involving edges $(c_a,v_i)$ and $(c_b,v_j)$, let $s=\mathbf e_a+\mathbf e_b$ and $q=\mathbf e_i+\mathbf e_j$. The update is $H'=H+sq^T$, so for any old codeword $x\in\ker(H)$,
\begin{equation}
    H'x=(x_i\oplus x_j)s.
    \label{eq:hgp_app_clean_syndrome}
\end{equation}
Consequently, a codeword becomes detectable if and only if its two endpoint bits differ, yielding $\wt(\mathbf b_i\oplus\mathbf b_j)$ detected codewords.

For a \emph{swap-remove} action, suppose $(c_a,v_i)$ and $(c_b,v_j)$ are removed, $(c_a,v_j)$ is already present, and $(c_b,v_i)$ is added. Then
\begin{equation}
 \Delta H
 =\mathbf e_a\mathbf e_i^T
 +\mathbf e_b\mathbf e_i^T
 +\mathbf e_b\mathbf e_j^T,
 \label{eq:hgp_app_swap_remove_update}
\end{equation}
and an old codeword $x$ has modified syndrome
\begin{equation}
 H'x=x_i\mathbf e_a+(x_i\oplus x_j)\mathbf e_b.
 \label{eq:hgp_app_swap_remove_syndrome}
\end{equation}
Because $a\neq b$, the modified syndrome vanishes if and only if $x_i=x_j=0$. Thus, a codeword becomes detectable when at least one of the selected variable nodes belongs to its support. The number of such codewords is $\wt(\mathbf b_i\lor\mathbf b_j)$. Together with the clean-swap result, this establishes Eq.~\eqref{eq:hgp_detection_count}.

\subsubsection{Cost of Detection-Count Evaluation}

Let $E$ denote the number of Tanner-graph edges and $T=|\mathcal E_{\min}(H)|$ the number of minimum-weight codewords. There are at most $O(E^2)$ pairs of existing edges from which swap proposals can be constructed. Evaluating the detection count independently for every edge pair by checking all $T$ codewords requires $O(E^2T)$ operations in the worst case.

The error-incidence representation reduces redundant calculations because the detection count depends only on the selected variable-node pair $(i,j)$ and the action type, rather than the check-node endpoints. Computing the detection counts for all $O(n_c^2)$ variable-node pairs therefore requires $O(n_c^2T)$ operations. Furthermore, if $g\leq n_c$ denotes the number of distinct error-incidence vectors, grouping variable nodes with identical incidence vectors reduces the number of distinct detection-count calculations to $O(g^2)$, requiring $O(g^2T)$ operations.

These counts are used to prioritize variable-node pairs before generating the corresponding Tanner-graph modifications. The stated complexity concerns detection-count evaluation; generating valid modifications and checking the resulting matrices require additional computation.

\subsection{Screening Newly Introduced Codewords}
\label{app:hgp_coset}

A few simple checks can reduce the computational cost of the search. Before computing the truncated weight enumerator of a candidate parent matrix $H'$, we first check whether it contains a nonzero codeword of weight below $d_{\mathrm{floor}}$, defined as the distance at the beginning of the outer search round. Candidates containing such codewords are rejected.

Although a Tanner graph modification may make existing minimum weight codewords detectable, it may also introduce new codewords of smaller weight. Since all nonzero codewords of the original code have weight at least $d_{\mathrm{floor}}$, any nonzero codeword of the modified code with smaller weight must be newly introduced. We therefore examine the newly introduced codewords in $\ker(H')\setminus\ker(H)$. We derive the conditions for identifying these codewords separately for clean swap and swap-remove actions.

\subsubsection{Clean Swaps}

Consider a clean swap modification $H'=H+sq^T$, where $s=\mathbf e_a+\mathbf e_b$ and $q=\mathbf e_i+\mathbf e_j$ correspond to the swapped edges $(c_a,v_i)$ and $(c_b,v_j)$, as defined in Appendix~\ref{app:hgp_actions}. The syndrome of any binary vector $y\in\mathbb F_2^{n_c}$ under the modified matrix is
\begin{equation}
    H'y=Hy+(q^Ty)s.
    \label{eq:hgp_app_clean_general}
\end{equation}

First, consider an existing codeword $x\in\ker(H)$. Since $Hx=0$, we have
\begin{equation}
    H'x=(x_i\oplus x_j)s,
\end{equation}
where $q^Tx=(\mathbf e_i+\mathbf e_j)^Tx = x_i\oplus x_j$. Thus, the codeword becomes detectable if exactly one of the selected variable nodes belongs to its support. If both or neither belong to its support, the codeword remains in $\ker(H')$.

We next identify the newly introduced codewords, which satisfy $H'y=0$ but $Hy\neq0$. From Eq.~\eqref{eq:hgp_app_clean_general}, this occurs if and only if
\begin{equation}
    Hy=s,\qquad q^Ty=1.
    \label{eq:hgp_app_incoming_clean}
\end{equation}
Indeed, $q^Ty=0$ would require $Hy=0$, whereas $q^Ty=1$ and $Hy=s$ give $H'y=Hy+s=s+s=0$.

Therefore, the newly introduced codewords are exactly the solutions of the affine linear system
\begin{equation}
    \mathcal C_{s,q} = \left\{y:\begin{bmatrix}H\\q^T\end{bmatrix}y = \begin{bmatrix}s\\1\end{bmatrix}
    \right\}.
    \label{eq:hgp_app_clean_coset}
\end{equation}

If this system has a particular solution $y_0$, every solution can be obtained by adding $y_0$ to a vector in the null space of the augmented matrix:
\begin{equation}
    \mathcal C_{s,q} = y_0 + \ker\!\begin{bmatrix}H\\q^T\end{bmatrix}.
    \label{eq:hgp_app_affine_clean}
\end{equation}
Let $M=\begin{bmatrix}H\\q^T\end{bmatrix}$. For any $u\in\ker(M)$, we have $M(y_0\oplus u)=My_0\oplus Mu = \begin{bmatrix}s\\1\end{bmatrix}$. Conversely, the difference between any solution and $y_0$ belongs to $\ker(M)$.

Since the surviving original codewords already satisfy the distance constraint, it is sufficient to examine $\mathcal C_{s,q}$. We reject the candidate as soon as we find
\begin{equation}
    y\in\mathcal C_{s,q}
    \quad\text{such that}\quad
    \wt(y)<d_{\mathrm{floor}}.
    \label{eq:hgp_app_clean_safety}
\end{equation}

Moreover, a rank-preserving clean swap that makes at least one existing codeword detectable replaces exactly half of the original codewords with newly introduced codewords.

To see this, let $x_0\in\ker(H)$ be an original codeword that becomes detectable by the swap. Since $Hx_0=0$, we have $q^Tx_0=1$ and $H'x_0=s\neq0$. For any surviving original codeword $x\in\ker(H)$ with $q^Tx=0$, the vector $x\oplus x_0$ also belongs to $\ker(H)$ by linearity. However,
\begin{align}
q^T(x\oplus x_0)
&=q^Tx\oplus q^Tx_0 \nonumber\\
&=0\oplus1=1.
\end{align}
Thus, $x\oplus x_0$ becomes detectable. Conversely, adding $x_0$ to $x\oplus x_0$ recovers $x$. Therefore, every surviving original codeword corresponds to exactly one detected original codeword, and their numbers are equal.

Since the original code contains $2^{k_c}$ codewords, exactly $2^{k_c-1}$ remain in both kernels. If the modification preserves $\operatorname{rank}(H)$, the modified code also contains $2^{k_c}$ codewords. The remaining $2^{k_c-1}$ codewords are therefore newly introduced.

\subsubsection{Swap-Remove Actions}

For a swap-remove action, two existing edges $(c_a,v_i)$ and $(c_b,v_j)$ are removed, and the edge $(c_b,v_i)$ is added, as defined in Appendix~\ref{app:hgp_actions}. The syndrome of any binary vector $y$ under the modified matrix is
\begin{equation}
    H'y=Hy+y_i\mathbf e_a + (y_i\oplus y_j)\mathbf e_b.
\end{equation}

Unlike a clean swap, the syndrome change depends on the individual values of $y_i$ and $y_j$. We therefore consider each of the four possible endpoint bit patterns $p=(p_i,p_j)\in\mathbb F_2^2$, where $(y_i,y_j)=p$.

For each pattern, define the syndrome change
\begin{equation}
    s_p=p_i\mathbf e_a + (p_i\oplus p_j)\mathbf e_b.
    \label{eq:hgp_app_swap_remove_sp}
\end{equation}
A vector $y$ is a codeword of the modified code if and only if $Hy=s_p$ and $(y_i,y_j)=p$.
The four patterns give
\begin{equation}
\begin{array}{c|c}
    (p_i,p_j)&s_p\\\hline
    (0,0)&0\\
    (1,0)&\mathbf e_a+\mathbf e_b\\
    (0,1)&\mathbf e_b\\
    (1,1)&\mathbf e_a
\end{array}
\label{eq:hgp_app_swap_remove_patterns}
\end{equation}

For $p=(0,0)$, the syndrome change is zero, so any codeword of the modified code with this pattern is also a codeword of the original code. For the other three patterns, $s_p\neq0$. Hence, vectors satisfying $Hy=s_p$ have nonzero original syndromes that become zero after the modification, making them newly introduced codewords.

To identify them, we define an affine solution set for each pattern:
\begin{equation}
    \mathcal C_p= \left\{y:\begin{bmatrix}H\\ \mathbf e_i^T\\ \mathbf e_j^T\end{bmatrix}y = \begin{bmatrix}s_p\\p_i\\p_j\end{bmatrix}\right\}.
    \label{eq:hgp_app_swap_remove_coset}
\end{equation}
The first constraint specifies the original syndrome, while the last two fix the values of $y_i$ and $y_j$.

Therefore, the newly introduced codewords are exactly the union of the three solution sets corresponding to nonzero endpoint patterns:
\begin{equation}
    \ker(H')\setminus\ker(H) = \mathcal C_{(1,0)} \cup \mathcal C_{(0,1)} \cup \mathcal C_{(1,1)}.
    \label{eq:hgp_app_swap_remove_new}
\end{equation}

We reject the candidate if any of these three sets contains a codeword satisfying
\begin{equation}
    \wt(y)<d_{\mathrm{floor}}.
    \label{eq:hgp_app_swap_remove_safety}
\end{equation}

\paragraph*{Screening implementation.}

For both modification types, we use Gaussian elimination over $\mathbb F_2$ to obtain a basis of $\ker(H)$. For each required syndrome $s$, if $Hy=s$ is consistent, we find a particular solution $y_0$ and enumerate $y_0+\ker(H)$, retaining only vectors satisfying the corresponding endpoint bit constraints.

The enumeration terminates as soon as a codeword of weight below $d_{\mathrm{floor}}$ is found. Candidates that pass this screening and the separate rank preservation check are subsequently evaluated using the truncated weight enumerator.

\subsection{Exact Codeword Weight Enumerator Evaluation}
\label{sec:hgp_exact_enumeration}

For a classical parent matrix $H\in\mathbb F_2^{m_c\times n_c}$, we compute the weight enumerator coefficients $\widehat A_w(H)$ of Eq.~\eqref{eq:hgp_weight_multiplicity} by enumerating the codewords in $\ker(H)$. The optimizer also requires the complete set of minimum-weight nonzero codewords to guide Tanner-graph modifications.

Let $k_c=n_c-\operatorname{rank}(H)$ denote the dimension of the classical parent code. Using Gaussian elimination over $\mathbb F_2$, we obtain a basis $\{v_1,\ldots,v_{k_c}\}$ of $\ker(H)$. Every parent codeword can then be expressed uniquely as
\begin{equation}
    x(a)=\bigoplus_{i=1}^{k_c}a_iv_i,
    \quad a\in\mathbb F_2^{k_c}.
\label{eq:hgp_kernel_enumeration}
\end{equation}

By enumerating all $2^{k_c}$ choices of $a$, we obtain the complete codeword set. For each weight $w\geq1$, the corresponding weight enumerator coefficient is
\begin{equation}
\widehat A_w(H) = \sum_{a\in\mathbb F_2^{k_c}\setminus\{0\}} \mathbf{1}\!\left[\wt(x(a))=w\right].
\label{eq:hgp_app_weight_enumerator}
\end{equation}
The minimum distance is the smallest nonzero weight found, and all codewords attaining this weight are retained for error-guided action generation.

The procedure enumerates $2^{k_c}$ codewords, with additional costs for constructing their binary representations and computing their Hamming weights. In a direct implementation, generating each combination from the basis requires at most $O(k_c)$ vector XOR operations, giving $O(k_c 2^{k_c})$ such operations in total.

This exponential dependence on $k_c$ makes exact enumeration impractical for large parent-code dimensions. More generally, computing the minimum distance of an arbitrary binary linear code is NP-hard~\cite{641542}.

For the full-row-rank parent matrices considered in our numerical results, $k_c=n_c-m_c$. The largest parent-code dimension is $k_c=15$, corresponding to $2^{15}=32768$ codewords and an HGP code encoding $K=k_c^2=225$ logical qubits. Complete enumeration is therefore feasible for the benchmark instances.

Because every parent codeword is enumerated, the weight enumerator coefficients and minimum distance are determined exactly. Only coefficients with $1\leq w\leq W_{\max}$ contribute to the truncated score $S(H)$.

\subsection{Iterative Tanner-Graph Optimization}
\label{app:hgp_search}

A single Tanner-graph modification need not remove the complete minimum-weight codeword layer. We therefore consider sequences of at most $L$ Tanner-graph modifications, retaining at most $B$ intermediate states at each depth. At each intermediate state, we recompute the exact weight enumerator and update the minimum-weight codeword set used to guide subsequent actions. The minimum-weight codewords identified at the beginning of the outer round are retained separately to measure the overall detection count of a modification sequence.

From a partial parent matrix $H_p$, we propose at most $M_{\mathrm{act}}$ promising \emph{clean-swap} and \emph{swap-remove} actions using the incidence score in Eq.~\eqref{eq:hgp_detection_count}. We generate only valid Tanner-graph modifications and reject candidate states that change the parent rank, revisit a state within the current sequence, or reduce the distance below the outer-round floor. The conditions of Appendix~\ref{app:hgp_coset} allow unsafe modifications to be rejected before computing the complete child-codeword weight enumerator. Surviving candidates are evaluated exactly and assigned their own minimum-weight codeword sets.

At each search depth, the retained partial states are ranked primarily by their truncated weight enumerator score $S(H')$, with lower scores preferred. When multiple candidates have the same score, we prefer the candidate that makes more of the original minimum-weight codewords detectable.

Let $H_0$ denote the parent matrix at the beginning of the outer round, and let $H'=a_{1:t}(H_0)$ denote the matrix obtained after a sequence of $t$ modifications. The detection count for the sequence is defined as
\begin{equation}
 N_{\mathrm{det}}(H_0,a_{1:t}) = \left|\left\{x\in\mathcal E_{\min}(H_0): H'x\neq 0 \right\}\right|.
 \end{equation}
The weight enumerator is recomputed at each intermediate state to account for newly introduced low-weight codewords.

For the single-parent outer search used in our experiments, we select the terminal candidate with the lowest weight enumerator score, using the number of original minimum-weight codewords made detectable as a secondary criterion. The selected candidate becomes the next outer-round parent if it increases the minimum distance, reduces the minimum-weight multiplicity at unchanged distance, or improves the weight enumerator score when both quantities remain unchanged. Otherwise, the search terminates.

\subsection{Logical Error Rate Evaluation and Weight Enumerator Score}
\label{sec:hgp_score_validation}

The score $S(H)$ of Eq.~\eqref{eq:general_score} is used to rank candidate parent codes, rather than to predict their numerical logical error rates. To examine its relationship with decoding performance, we analyze candidate HGP codes generated by a separate LER-guided beam search using random Tanner-graph edge swaps.

For both this analysis and the numerical comparisons in Sec.~\ref{sec:numerical_results}, we evaluate LERs using BP+OSD Monte Carlo simulations under independent bit-flip noise at $p=0.03$. We use the BP+OSD decoder implemented in the \texttt{ldpc} package~\cite{Roffe_2020}, with min-sum BP, a scaling factor of $0.625$, a parallel update schedule, a maximum of $\lfloor n/10\rfloor$ BP iterations, and channel prior $p$. When BP fails to converge, order-$2$ combination-sweep OSD (OSD-CS) is applied. A trial is counted as a logical failure if the residual error anticommutes with any $Z$-type logical operator.

For each candidate evaluated during the LER-guided search, we subsequently compute the exact truncated codeword weight enumerator score $S(H)$ using the same parameters employed in our adversarial optimization. The score was not used during the LER-guided search.

\begin{figure*}
    \centering
    \includegraphics[width=0.98\linewidth]{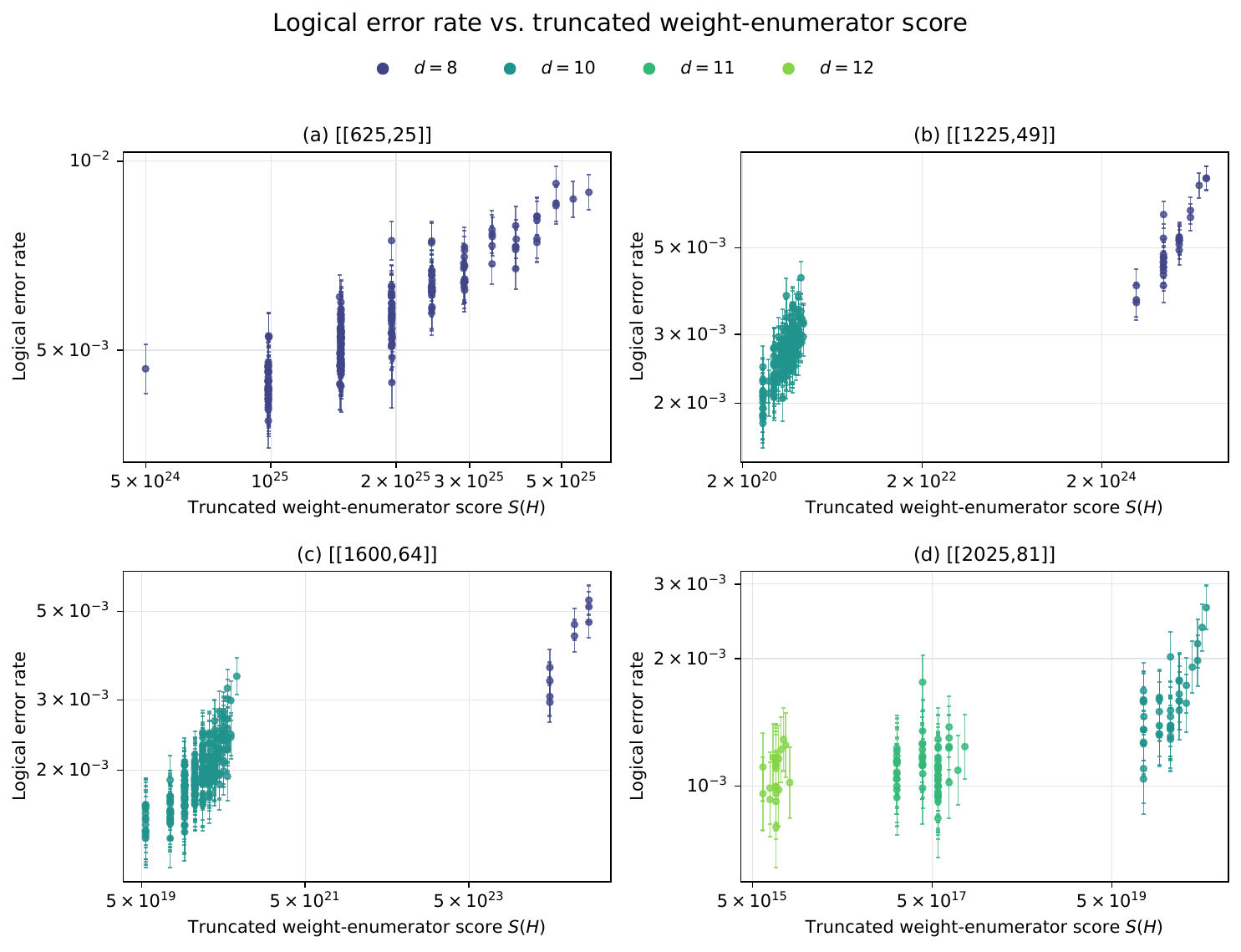}
    \caption{
    \textbf{Logical error rate versus truncated codeword weight enumerator score.} Each point represents a candidate HGP code evaluated during an LER-guided beam search using random Tanner-graph edge swaps, with beam width $3$ and $10$ search rounds. Candidates satisfying the distance-screening criterion were evaluated using BP+OSD under independent bit-flip noise at $p=0.03$, with $10^5$ Monte Carlo trials per code. The truncated weight enumerator score $S(H)$ of Eq.~\eqref{eq:general_score} was computed separately using exact codeword enumeration with $W_{\max}=18$ and $\gamma=0.0034$, and was not used during the LER-guided search. Initial codes are excluded from the plot. Error bars indicate $95\%$ Wilson score confidence intervals, and colors distinguish distances of the resulting quantum codes. The Spearman rank correlations between $S(H)$ and LER are $0.88$, $0.84$, $0.82$, and $0.69$ for panels (a)--(d), respectively.}
    \label{fig:LER_vs_score}
\end{figure*}

As shown in Fig.~\ref{fig:LER_vs_score}, candidates with lower weight enumerator scores generally exhibit lower LERs, supporting the use of the score to compare candidate codes. This trend is also observed among candidates with the same code distance in several benchmarks. However, the relationship is not uniform, and the score does not uniquely determine decoder-specific LER.

\section{Additional Details for BB Code Optimization}
\label{app:bb}

\subsection{Initial Code Generation}
\label{app:bb_initial_codes}

For each lattice pair $(\ell,m)$ satisfying $n_{\min}\leq 2\ell m\leq n_{\max}$, we generate BB candidates $Q=(A,B)$ over $R_{\ell,m} = \mathbb F_2[x,y]/(x^\ell-1,y^m-1)$. Since interchanging the two lattice directions gives an equivalent parameterization, we restrict to $\ell\leq m$. For stabilizer weight $2t$, each defining polynomial contains $t$ distinct monomials. In the weight-$6$ search, $t=3$; the same procedure also supports weight-$8$ candidates with $t=4$. The monomial supports of $A$ and $B$ are sampled independently and uniformly from the $t$-element subsets of $\mathbb Z_\ell\times\mathbb Z_m$.

For every candidate, the number of encoded logical qubits is computed exactly:
\begin{equation}
k=2\dim(\ker A\cap\ker B) = 2\left(\ell m - \operatorname{rank} \begin{bmatrix}A\\B\end{bmatrix}\right).
\label{eq:bb_appendix_exact_k}
\end{equation}
Here $A$ and $B$ also denote their associated $\ell m\times\ell m$ binary matrices. The second equality follows from the rank-nullity theorem. We reject candidates that violate the prescribed minimum dimension or rate and, when required, connectivity of the combined CSS Tanner graph. These checks use exact binary arithmetic; BP+OSD is not used to determine $k$.

Connectivity can be checked directly from the monomial exponents. Let $U_A$ and $U_B$ denote their supports, and choose $u_A\in U_A$ and $u_B\in U_B$. Define
\begin{equation}
G= \left\langle\{u-u_A:u\in U_A\} \cup \{v-u_B:v\in U_B\}\right\rangle \leq\mathbb Z_\ell\times\mathbb Z_m.
\label{eq:bb_connectivity_subgroup}
\end{equation}
These differences generate the lattice displacements between check nodes connected through shared qubits. The combined CSS Tanner graph is connected precisely when $G=\mathbb Z_\ell\times\mathbb Z_m$. This algebraic test avoids constructing the full Tanner graph for every random sample.

Only candidates satisfying the feasibility requirements are retained. We group them by their number of encoded logical qubits $k$ and remove duplicate polynomial descriptions under the BB symmetries considered in our search. Since not all possible code equivalences are considered, some equivalent codes may remain. A bounded number of candidates from each feasible $k$ group is then selected for optimization using the adversarial framework.

For the initial weight-$6$ search ($50\leq n\leq400$), we consider all $248$ lattice pairs $(\ell,m)$ satisfying $3\leq\ell\leq m$ and $50\leq2\ell m\leq400$. For each lattice, we sample $20{,}000$ connected polynomial pairs. After grouping the candidates by their number of encoded logical qubits $k$ and removing symmetry-equivalent descriptions, we select up to four candidates for each observed $k\geq12$ within each lattice for optimization using the adversarial framework. For the extended weight-$6$ search, the sampling budget varies from $10{,}000$ to $20{,}000$ pairs per lattice. For weight-$8$ codes, we sample up to $30{,}000$ pairs per lattice for $n\leq150$, and between $10{,}000$ and $20{,}000$ pairs per lattice for larger codes.

\subsection{Polynomial Representation and Translation Orbits}
\label{sec:BB_algebra_logical_representation}

\subsubsection{Logical Operators as Polynomial Pairs}

Using the polynomial representation of BB codes and logical operators discussed by Eberhardt and Steffan~\cite{eberhardt2024logicaloperatorsfoldtransversalgates}, we represent the binary support vector of a pure-$X$ or pure-$Z$ Pauli operator as
\begin{equation}
    \boldsymbol\lambda
    =(\boldsymbol\lambda_L,\boldsymbol\lambda_R)
    \in\mathbb F_2^{2\ell m},
\end{equation}
where each component indexes an $\ell\times m$ torus. Using $r=mi+j$, with $0\leq i<\ell$ and $0\leq j<m$, we identify the two blocks with polynomials
\begin{align}
f(x,y)
&=\sum_{i=0}^{\ell-1}\sum_{j=0}^{m-1}
(\boldsymbol\lambda_L)_{mi+j}x^{-i}y^{-j},\\
g(x,y)
&=\sum_{i=0}^{\ell-1}\sum_{j=0}^{m-1}
(\boldsymbol\lambda_R)_{mi+j}x^{-i}y^{-j}.
\end{align}
All exponents are interpreted modulo $(\ell,m)$. The inverse-exponent representation is consistent with the cyclic-shift convention of Sec.~\ref{sec:bb_background}. For a single-register support vector $\boldsymbol v\in\mathbb F_2^{\ell m}$, a monomial $P_u=x^{u_x}y^{u_y}$ acts as
\begin{equation}
    (P_u\boldsymbol v)_r = \boldsymbol v_{r+u},
\end{equation}
where lattice indices are taken modulo $(\ell,m)$. Consequently, a matrix block containing $P_u$ connects check node $c_r$ to the qubit at $r+u$.

We denote pure-type Pauli operators by $X(f,g)$ and $Z(f,g)$. Their weight is
\begin{equation}
    \wt(f,g)
    =|\supp(f)|+|\supp(g)|,
\end{equation}
where $\supp(f)$ and $\supp(g)$ denote the physical support positions of their corresponding binary vectors.

For $H_X=[A\mid B]$ and $H_Z=[B^T\mid A^T]$, the zero-syndrome conditions are
\begin{align}
    B^Tf+A^Tg&=0
    &&\text{for }X(f,g),\\
    Af+Bg&=0
    &&\text{for }Z(f,g).
\end{align}
Here, $f$ and $g$ are identified with their binary coefficient vectors. Matrix transposition corresponds to inverting the polynomial variables, so $A^T$ and $B^T$ are represented by $A(x^{-1},y^{-1})$ and $B(x^{-1},y^{-1})$, respectively.

A zero-syndrome $X$-type operator is nontrivial only if its support vector lies outside $\operatorname{row}(H_X)$; similarly, a zero-syndrome $Z$-type operator must lie outside $\operatorname{row}(H_Z)$. Both conditions are checked for every retained BP+OSD result.

\subsubsection{Translation Symmetry and Logical Orbits}

For $s=(a,b)\in\mathbb Z_\ell\times\mathbb Z_m$, simultaneous translation of the two physical qubit registers by $s$ acts as
\begin{align}
    \tau_sX(f,g)
    &=X(x^{-a}y^{-b}f,x^{-a}y^{-b}g),\\
    \tau_sZ(f,g)
    &=Z(x^{-a}y^{-b}f,x^{-a}y^{-b}g).
\end{align}
The inverse exponents arise from the polynomial representation of physical support vectors defined above.

Translations preserve the stabilizer and logical-operator spaces and do not change Pauli weight. We define
\begin{equation}
    \mathcal O_{\mathrm{tr}}(\Lambda) = \{\tau_s\Lambda:s\in\mathbb Z_\ell\times\mathbb Z_m\}.
    \label{eq:bb_translation_orbit}
\end{equation}

The translation group $G=\mathbb{Z}_{\ell}\times\mathbb{Z}_{m}$ acts on logical operators by cyclic shifts. Each identified operator is represented by a canonical translated support, separately in the $X$ and $Z$ sectors. The orbit-stabilizer theorem~\cite{dummit2004abstract} states that the size of an orbit equals the order of the acting group divided by the number of group elements that leave the object unchanged. Since $|G|=\ell m$, the number of distinct translated operators is
\begin{equation}
    |\mathcal O_{\mathrm{tr}}(\Lambda)|
    = \frac{\ell m}
    {|\{s\in G:\tau_s\Lambda=\Lambda\}|}.
    \label{eq:bb_orbit_size}
\end{equation}
Each orbit contributes one representative to the detection-count calculation, whereas its full orbit size contributes to the sampled weight enumerator coefficient. This avoids duplicate counting of sampled supports while preserving the multiplicities of their translated copies.

For two monomial positions $u=(i,j)$ and $v=(i',j')$, their directed relative displacement is
\begin{equation}
    \delta(u,v) = v-u = \big((i'-i)\bmod\ell, (j'-j)\bmod m\big).
    \label{eq:bb_relative_shift}
\end{equation}
The corresponding monomial multiplier is $x^{\delta_x}y^{\delta_y}$.

\subsection{Efficient Relative-Shift Screening}
\label{app:bb_shift_details}

For an identified logical-operator representative $\Lambda$ and a polynomial $P\in\{A,B\}$, let $S_\Lambda^{(P)}$ be the relevant support component defined in Sec.~\ref{sec:polynomial_modifications}. As shown in Eq.~\eqref{eq:bb_invariant_shifts}, a single-monomial replacement with displacement $\delta$ makes $\Lambda$ detectable precisely when
\begin{equation}
    S_\Lambda^{(P)}+\delta
    \neq S_\Lambda^{(P)}.
\label{eq:bb_app_shift_detection}
\end{equation}

The invariant displacements can be obtained without checking all $\ell m$ possible shifts. For any nonempty support $S\subseteq\mathbb Z_\ell\times\mathbb Z_m$, fix an anchor $r_0\in S$. If $S+\delta=S$, then $r_0+\delta\in S$. Consequently, every invariant displacement belongs to
\begin{equation}
    \mathcal D(S)=\{s-r_0:s\in S\}.
\label{eq:bb_invariant_candidates}
\end{equation}
We therefore test $S+\delta=S$ only for $\delta\in\mathcal D(S)$, requiring at most $|S|$ candidate shifts. Using a set representation, each test requires $O(|S|)$ membership checks, giving $O(|S|^2)$ membership checks in total, compared with $O(\ell m|S|)$ for testing all possible displacements. If $S=\varnothing$, every displacement preserves it, and modifying the corresponding polynomial alone cannot detect that operator.

For each polynomial $P$, we form the set of \emph{feasible} displacements: those induced by at least one valid replacement of an existing monomial by an absent allowed monomial. The detection count of a feasible pair $(P,\delta)$ is obtained from the invariant sets, as in Eq.~\eqref{eq:bb_shift_coverage}. Pairs with the same detection count are grouped together, and the groups are considered in descending order of detection count. For each selected group, we generate the corresponding valid monomial replacements $P_u\mapsto P_{u+\delta}$.

All concrete replacements realizing the same $(P,\delta)$ have the same detection incidence on the identified translation orbits. For a $Z$-type operator with affected support vector $f$, the syndrome change is
\begin{equation}
    \Delta\sigma = P_u(I+P_\delta)f,
\end{equation}
where $P_\delta=x^{\delta_x}y^{\delta_y}$. Since $P_u$ is a permutation matrix, the syndrome weight and detectability depend only on $\delta$, not on the source monomial position $u$. For $X$-type operators, the corresponding matrices are transposed, yielding a displacement $-\delta$. The same support-invariance criterion applies because invariance under $\delta$ is equivalent to invariance under $-\delta$.

When two monomial replacements are applied jointly, their syndrome changes add over $\mathbb F_2$. If $\Delta H_1$ and $\Delta H_2$ represent the changes to the parity-check matrix relevant to a logical-operator support $\lambda$, then
\begin{equation}
 \sigma_{Q'}(\lambda)
  =(\Delta H_1+\Delta H_2)\lambda
  =\Delta H_1\lambda\oplus\Delta H_2\lambda,
 \label{eq:bb_two_move_signature}
\end{equation}
where the original operator has zero syndrome in $Q$. The joint detection count must therefore be computed from the XOR-combined syndromes, since two modifications that individually make an operator detectable may cancel one another.

\subsection{Constrained BP+OSD and Sampled Weight Enumerator Evaluation}
\label{app:bb_bposd_details}

For each admissible BB code, we compute bases of the $X$- and $Z$-logical quotient spaces. Following the BP+OSD-based distance-estimation procedure of Bravyi \textit{et al.}~\cite{bbcode}, we sample a nonzero linear combination of the $X$-logical basis vectors, denoted by $\eta_X$, and approximately solve
\begin{equation}
    \min_z\ \wt(z)
    \quad\text{subject to}\quad
    \begin{bmatrix}H_X\\\eta_X^T\end{bmatrix}z
    =\begin{bmatrix}0\\1\end{bmatrix}
    \pmod 2.
    \label{eq:bb_appendix_constrained_bposd}
\end{equation}
Here, $\eta_X$ represents a nontrivial $X$-logical operator. The zero-syndrome constraint requires $H_Xz=0$, while $\eta_X^Tz=1$ ensures that $z$ anticommutes with $\eta_X$, excluding $Z$-stabilizers. We use BP+OSD on the augmented parity-check system and verify the constraints exactly before retaining a returned vector. An analogous procedure identifies $X$-type logical operators by interchanging the roles of $X$ and $Z$. Each randomly selected nonzero logical-class combination defines a constrained decoding problem. We refer to one BP+OSD solve of such a problem as a probe. Multiple probes are performed in both logical sectors to identify low-weight logical operators.

The logical operators identified by BP+OSD are grouped into translation orbits under simultaneous cyclic shifts of the two qubit registers. We retain one representative of each distinct translation orbit.

We use $\gamma=0.1$ throughout the BB searches. For the initial weight-$6$ search ($50\leq n\leq400$), we set $W_{\max}=50$. For the extended weight-$6$ search ($n\leq800$) and the weight-$8$ search, we use $W_{\max}=30$. These parameters remain fixed within each search run.

When $d_{\mathrm{BP}}>W_{\max}$, the sampled score is zero. However, the observed minimum-weight orbits are still retained to guide subsequent polynomial modifications. Since BP+OSD may not identify every low-weight logical operator, a zero score does not certify that the true quantum distance exceeds $W_{\max}$.

We maintain separate collections for action generation and candidate evaluation. The observed minimum-weight orbits determine the primary detection count, while additional low-weight orbits may be used to distinguish actions with equal detection counts. All identified orbits within the weight cutoff contribute to the sampled weight enumerator score.

Logical supports discovered in previous evaluations are stored in an archive. For a modified code, an archived $Z$ support $z$ is retained as a logical operator only if
\begin{equation}
    H_X'z=0,\qquad
    z\notin\operatorname{row}(H_Z'),
\label{eq:bb_archive_z_validation}
\end{equation}
with analogous conditions for $X$ supports. Thus, an archived operator may become detectable or belong to the stabilizer space after a modification and is not automatically included in the updated score.

The observed distance $d_{\mathrm{BP}}$ is the smallest weight among the currently identified nontrivial logical operators and therefore provides an upper bound on the true quantum distance. We also perform exact checks for short nontrivial logical operators to reject candidates violating the prescribed distance floor. These checks certify the absence of lower-weight logical operators only within the weight range examined exhaustively.

For exact distance certification of selected BB codes, we solve the MILP problems described in Sec.~\ref{sec:bb_numerical_results} using the HiGHS solver~\cite{Huangfu_2018} through SciPy. Distances are certified only when optimality is established in both logical sectors.

The BP+OSD evaluation is performed in stages. An initial set of probes screens candidate codes, while promising candidates undergo further evaluation with progressively larger probe budgets. All valid logical operators identified during these stages, together with validated archived operators, contribute to the sampled weight enumerator. Since the set of identified logical operators depends on the probe budget, the sampled weight enumerator score is used as a heuristic for ranking candidates rather than as a predictor of logical error rate.

We use min-sum BP with scaling factor $0.625$, a maximum of $1000$ iterations, and prior error probability $p=0.05$, followed by OSD-CS of order $2$. This prior error probability is a heuristic parameter for identifying low-weight logical operators, rather than a physical noise rate used for LER evaluation. For the initial weight-$6$ search, the screening, intermediate, and full evaluation stages use $16$, $64$, and $256$ independently sampled probes per logical sector, respectively. For the extended weight-$6$ and weight-$8$ searches, the stages instead use cumulative budgets of $8$, $32$, and $128$ probes per sector, reusing previously computed results.

To assess the reliability of the reported distance upper bounds, we independently reevaluate the selected BB candidates using BP+OSD with fresh random seeds. Probes are performed in batches of $128$ per logical sector. We monitor the smallest logical-operator weight found in each sector and reset a $10$-minute timer whenever a lower-weight operator is identified in either sector. Probing continues without a fixed limit on the number of probes and stops when neither sector has improved for $10$ minutes of wall-clock time.

The $123$ candidates are evaluated using six parallel single-threaded workers (see Appendix~\ref{app:hardware} for hardware specifications). Across these candidates, the final no-improvement interval contains between $2{,}688$ and $421{,}376$ probes per logical sector, with a median of $21{,}888$ probes. The number of probes completed within this interval depends on the code size and the number of concurrently evaluated codes.

For each candidate with an uncertified distance, we report the smallest logical weight found across both sectors and all reevaluations, including the earlier fixed-budget runs. Since this stopping criterion does not guarantee that the true minimum distance has been found, all uncertified distances are reported as upper bounds.

\subsection{Iterative Polynomial Optimization}
\label{app:bb_algorithm}

At each search state, we group feasible polynomial--displacement pairs according to their minimum-weight orbit-detection counts, as described in Appendix~\ref{app:bb_shift_details}. The groups are considered in descending order of detection count. For each selected group, we generate valid single-monomial replacements and screen the resulting codes using exact dimension, connectivity, and short-logical checks. Candidates satisfying these initial constraints undergo staged BP+OSD evaluation, as described in Appendix~\ref{app:bb_bposd_details}. If no admissible candidate is found, we proceed to the next group.

When single-monomial replacements do not produce an admissible candidate, we may consider bounded pairs of replacements, either within the same polynomial or across both polynomials. Their combined detection counts are calculated using the XOR-combined syndromes of Eq.~\eqref{eq:bb_two_move_signature} to account for possible cancellation. Two-replacement actions may also be considered after search stagnation.

Each candidate must satisfy the prescribed minimum number of encoded logical qubits or rate and the applicable observed-distance floor. When the initial code has an observed distance below the requested floor, the search temporarily uses the smaller of the requested floor and the current observed distance, allowing the search to proceed. The procedure may also enforce additional constraints, such as preserving the number of encoded logical qubits or prohibiting reductions in observed distance.

We apply the adversarial framework by exploring short sequences of polynomial modifications. At each step, we generate and evaluate a bounded number of candidate modifications and update the identified logical-operator orbits after an accepted modification. Intermediate modifications may be accepted without immediately improving the best observed distance, subject to the admissibility constraints. The best code encountered is maintained separately, with preference given to larger observed distance and then a lower sampled weight enumerator score.

For the initial weight-$6$ search, we allow at most $30$ accepted moves, up to four accepted successor candidates per search state, and a target wall-clock time budget of $120$ seconds per trajectory. The extended weight-$6$ and weight-$8$ searches use at most $20$ accepted moves, up to two accepted successor candidates per search state, and a budget of $8192$ decoder solves per trajectory.

\section{Computational Resources}
\label{app:hardware}

Numerical experiments were performed using a laboratory workstation (Apple Mac Pro, 2019) equipped with a 24-core Intel Xeon W processor (2.7\,GHz) and 768\,GB of DDR4 memory (2933\,MHz), as well as the Easley computing cluster at the University of New Mexico Center for Advanced Research Computing (CARC), whose compute nodes are equipped with Intel Xeon Gold 6438Y+ processors and 64 CPU cores per node.

The BB distance reevaluation described in Appendix~\ref{app:bb_bposd_details} was performed on an Apple M1 Pro processor.
\end{document}